\documentclass[11pt,prd,aps,amsfonts,eqsecnum,superscriptaddress,nofootinbib,longbibliography,notitlepage]{revtex4-1}

\usepackage{lmodern}    % readable Latin Modern fonts, as in main.tex
\usepackage{microtype}  % better kerning/protrusion
\usepackage[english]{babel}
\usepackage{setspace}
\usepackage{atbegshi}

\usepackage{fancyhdr}

\usepackage{caption}
\usepackage{graphicx}
\usepackage{xcolor}
\usepackage{subcaption}
\usepackage{rotating}
\usepackage{amsmath, amssymb, graphics, amsthm, isomath}
\usepackage{physics}
\usepackage{verbatim}
\usepackage{tikz}
\usepackage{tikz-cd}
\usepackage{circuitikz}
\usetikzlibrary{patterns}
\usetikzlibrary{through,hobby}
\usetikzlibrary{decorations.markings}
\usetikzlibrary{fadings,shadings}
\usetikzlibrary{plotmarks}
\usetikzlibrary{positioning}
\usetikzlibrary{decorations,arrows}
\usetikzlibrary{decorations.pathreplacing}
\usetikzlibrary{chains, scopes, positioning, backgrounds, shapes, fit, shadows, calc, arrows.meta, decorations.pathreplacing}
\usepackage{blkarray}
\usepackage{svg}
\usepackage{mathrsfs}
\usepackage{algorithm}
\usepackage{algpseudocode}

\usepackage{xcolor}
\definecolor{mycitecolor}{rgb}{0.0, 0.45, 0.85}   % blue

\usepackage[
  colorlinks=true,
  linkcolor=mycitecolor,
  citecolor=mycitecolor,
  urlcolor=mycitecolor,
  hyperindex=true,
  linktocpage=true
]{hyperref}

\usepackage[capitalise,compress]{cleveref}
\usepackage{tcolorbox}

\newtcolorbox{shadedtheorem}{
  colback=gray!15,    % light gray background
  colframe=white,     % white border = no visible border
  boxrule=0pt,        % no frame line
  arc=0pt,            % square corners
  left=5pt,           % inner padding (optional)
  right=5pt,
  top=5pt,
  bottom=5pt
}

\usepackage{zref-savepos,zref-abspage,etoolbox}
\makeatletter
\zref@addprops{savepos}{abspage}
\newcounter{theoremshade}
\providecommand{\TheoremShadeTotal}{0}
\newcommand{\TheoremShadeStart}{%
  \stepcounter{theoremshade}%
  \zsavepos{thmshade-start-\arabic{theoremshade}}%
}
\newcommand{\TheoremShadeEnd}{%
  \ifhmode\unskip\par\fi
  \ifdim\lastskip=0pt\relax
    \zsavepos{thmshade-end-\arabic{theoremshade}}%
  \else
    \begingroup
    \skip@=\lastskip\vskip-\skip@
    \zsavepos{thmshade-end-\arabic{theoremshade}}%
    \nobreak\vskip\skip@
    \endgroup
  \fi
}
\newcommand{\TheoremShadeHook}[1]{%
  \AtEndEnvironment{#1}{\TheoremShadeEnd}%
}
\patchcmd{\@combineinserts}{\vskip\skip#2}{%
  \zsavepos{thmshade-foot-\thepage}\vskip\skip#2%
}{}{\PackageError{theoremshade}{Unable to locate RevTeX footnote boundary}{}}
\newdimen\thmshade@left
\newdimen\thmshade@right
\newdimen\thmshade@top
\newdimen\thmshade@bottom
\newdimen\thmshade@pagetop
\newdimen\thmshade@pagebottom
\newcount\thmshade@index
\AtBeginShipout{%
  \AtBeginShipoutAddToBox{%
    \begingroup
    \thmshade@pagetop=\dimexpr\paperheight-1in-\voffset-\topmargin-\headheight-\headsep\relax
    \thmshade@pagebottom=\dimexpr\thmshade@pagetop-\textheight-8pt\relax
    \ifnum\zref@extractdefault{thmshade-foot-\thepage}{abspage}{0}=\value{abspage}\relax
      \thmshade@pagebottom=\dimexpr\zposy{thmshade-foot-\thepage}sp-5pt\relax
    \fi
    \begin{tikzpicture}[remember picture,overlay]
    \thmshade@index=1
    \loop\ifnum\thmshade@index<\numexpr\TheoremShadeTotal+1\relax
      \edef\thmshade@start{thmshade-start-\the\thmshade@index}%
      \edef\thmshade@end{thmshade-end-\the\thmshade@index}%
      \edef\thmshade@firstpage{\zref@extractdefault{\thmshade@start}{abspage}{0}}%
      \edef\thmshade@lastpage{\zref@extractdefault{\thmshade@end}{abspage}{0}}%
      \ifnum\thmshade@firstpage>0\relax
      \ifnum\value{abspage}<\thmshade@firstpage\else
      \ifnum\value{abspage}>\thmshade@lastpage\else
        \thmshade@left=\dimexpr1in+\hoffset+\oddsidemargin-5pt\relax
        \if@twoside\ifodd\value{page}\else
          \thmshade@left=\dimexpr1in+\hoffset+\evensidemargin-5pt\relax
        \fi\fi
        \thmshade@right=\dimexpr\thmshade@left+\textwidth+10pt\relax
        \thmshade@top=\thmshade@pagetop
        \thmshade@bottom=\thmshade@pagebottom
        \ifnum\value{abspage}=\thmshade@firstpage
          \thmshade@top=\dimexpr\zposy{\thmshade@start}sp+\ht\strutbox+3pt\relax
        \fi
        \ifnum\value{abspage}=\thmshade@lastpage
         \thmshade@bottom=\dimexpr\zposy{\thmshade@end}sp-8pt\relax
        \fi
        \fill[black!6] ([xshift=\thmshade@left,yshift=\thmshade@bottom]current page.south west)
          rectangle ([xshift=\thmshade@right,yshift=\thmshade@top]current page.south west);
      \fi\fi\fi
      \advance\thmshade@index by1
    \repeat
    \end{tikzpicture}%
    \endgroup
  }%
}
\AtEndDocument{%
  \immediate\write\@auxout{\string\gdef\string\TheoremShadeTotal{\arabic{theoremshade}}}%
}
\makeatother

\newtheoremstyle{upright-hang}
  {6pt}   % space above
  {6pt}   % space below
  {\normalfont\parindent=1.5em\relax} % same upright body font, without indentation
  {0pt}   % theorem head indent
  {\bfseries\TheoremShadeStart} % theorem head font
  {:}     % punctuation after theorem head
  {0.5em} % space after theorem head
  {}      % theorem head spec; empty = default

\theoremstyle{upright-hang}
\newtheorem{thm}{Theorem}
\numberwithin{thm}{section}
\newtheorem{cor}[thm]{Corollary}

\newtheorem{lem}[thm]{Lemma}

\newtheorem{prop}[thm]{Proposition}

\newtheorem{defn}[thm]{Definition}

\TheoremShadeHook{thm}
\TheoremShadeHook{cor}
\TheoremShadeHook{alg}
\TheoremShadeHook{lem}
\TheoremShadeHook{hyp}
\TheoremShadeHook{prop}
\TheoremShadeHook{eg}
\TheoremShadeHook{claim}
\TheoremShadeHook{obs}
\TheoremShadeHook{defn}
\TheoremShadeHook{conj}
\TheoremShadeHook{rmk}

\renewcommand{\thesection}{\arabic{section}}
\renewcommand{\thesubsection}{\thesection.\arabic{subsection}}
\renewcommand{\thesubsubsection}{\thesubsection.\arabic{subsubsection}}

\makeatletter
\renewcommand{\p@subsection}{}
\renewcommand{\p@subsubsection}{}
\makeatother

\makeatletter
\fancypagestyle{plain}{%
  \fancyhf{}%
  \fancyfoot[C]{\thepage}%
}
\fancypagestyle{revtexfooter}{%
  \fancyhf{}%
  \fancyfoot[C]{\thepage}%
}
\makeatother
\AtBeginDocument{\setstretch{1.25}\pagestyle{revtexfooter}}
\makeatletter
\renewcommand\frontmatter@title@format{\LARGE\bfseries\centering\parskip\z@skip}
\def\frontmatter@affiliationfont{\normalfont\selectfont}
\newcommand{\AndySectionStar}[1]{%
  \par\addpenalty\@secpenalty
  \addvspace{3.5ex \@plus 1ex \@minus .2ex}%
  \noindent{\normalfont\Large\bfseries #1\par}%
  \nobreak\vspace{2.3ex \@plus .2ex}%
  \@afterheading}
\newcommand{\AndySubsectionStar}[1]{%
  \par\addpenalty\@secpenalty
  \addvspace{3.25ex \@plus 1ex \@minus .2ex}%
  \noindent{\normalfont\large\bfseries #1\par}%
  \nobreak\vspace{1.5ex \@plus .2ex}%
  \@afterheading}
\newcommand{\AndySubsubsectionStar}[1]{%
  \par\addpenalty\@secpenalty
  \addvspace{3.25ex \@plus 1ex \@minus .2ex}%
  \noindent{\normalfont\normalsize\bfseries #1\par}%
  \nobreak\vspace{1.5ex \@plus .2ex}%
  \@afterheading}
\renewcommand\@seccntformat[1]{\csname the#1\endcsname\quad}
\def\@hangfrom@section#1#2#3{\@hangfrom{#1#2}#3}
\def\@hangfroms@section#1#2{#1#2}
\renewcommand\section{\@ifstar{\AndySectionStar}{\@startsection {section}{1}{\z@}%
  {-3.5ex \@plus -1ex \@minus -.2ex}%
  {2.3ex \@plus .2ex}%
  {\normalfont\Large\bfseries}}}
\renewcommand\subsection{\@ifstar{\AndySubsectionStar}{\@startsection{subsection}{2}{-\parindent}%
  {-3.25ex\@plus -1ex \@minus -.2ex}%
  {1.5ex \@plus .2ex}%
  {\normalfont\large\bfseries}}}
\renewcommand\subsubsection{\@ifstar{\AndySubsubsectionStar}{\@startsection{subsubsection}{3}{-\parindent}%
  {-3.25ex\@plus -1ex \@minus -.2ex}%
  {1.5ex \@plus .2ex}%
  {\normalfont\normalsize\bfseries}}}
\renewcommand*\l@section[2]{%
  \ifnum \c@tocdepth >\z@
    \addpenalty\@secpenalty
    \addvspace{0.75em \@plus\p@}%
    \begingroup
      \parindent\z@
      \rightskip\@pnumwidth
      \parfillskip-\@pnumwidth
      \leavevmode\bfseries
      \setlength\@tempdima{2.3em}%
      \advance\leftskip\@tempdima
      \hskip-\leftskip
      #1\nobreak\hfil\nobreak\hb@xt@\@pnumwidth{\hss #2}\par
    \endgroup
  \fi}
\renewcommand*\l@subsection{\@dottedtocline{2}{1.5em}{3.2em}}
\renewcommand*\l@subsubsection{\@dottedtocline{3}{3.8em}{4.1em}}
\makeatother

\usepackage{mathtools}
\tikzstyle{densely dashed}= [dash pattern=on 4pt off 3pt]

\usepackage{dsfont}

\allowdisplaybreaks

\begin{document}

\title{Robust emergent symmetry at finite energy density in quantum LDPC codes with linear confinement}

\author{Andrew Lucas}
\email{andrew.j.lucas@colorado.edu}
\affiliation{Department of Physics and Center for Theory of Quantum Matter, University of Colorado, Boulder, CO 80309, USA}

\begin{abstract}
    The notion of an emergent symmetry in low-energy states of closed quantum systems is ubiquitous in theoretical physics.  However, a mathematically precise characterization of such an emergent symmetry, along with a proof of its stability in the presence of a broad class of perturbations, is generally an open problem.  In this paper, we provide an example where an emergent symmetry at low but non-zero energy density (above the ground state) can be explicitly verified.   We study quantum low-density parity-check codes with linear confinement: namely, where all sufficiently small (reduced) errors cost an energy proportional to their size.  The ``fixed point" code is exactly solvable and has a logical symmetry algebra, analogous to a ``1-form" symmetry on an expander graph.  We now perturb the fixed point code with arbitrary (but small) $q$-local perturbations.  In a very large number of low energy density states, a set of non-locally dressed fixed point logical symmetry operators are approximately conserved under the perturbed dynamics on time scales that diverge as the number of qubits $n\rightarrow \infty$, so long as the fixed point code distance grows faster than $\log n$.   The proof combines two recent ideas: quantum bottleneck theorems, modified for unitary dynamics, and a quantum Peierls condition that proves the existence of such bottlenecks in finite energy density states with subextensive (free) energy barriers.  The proof method we develop may be useful in establishing the existence of emergent symmetries in a broader class of problems.
\end{abstract}

\maketitle

\tableofcontents

\section{Introduction and summary}
\subsection{Emergent symmetry in physics}
The notion of an emergent symmetry is ubiquitous in physics.  One classic example lies at the quantum phase transition between a ferromagnet and a paramagnet in the one-dimensional transverse field Ising model, which has an emergent $1+1$-dimensional conformal symmetry group \cite{Pfeuty1970Ising,ChelkakHonglerIzyurov2015Spins,Li2019QuantumIsingFK}.  Less rigorously, it is widely believed that many other microscopic lattice models can realize conformal field theories at special points in parameter space.  Operationally, the meaning of emergent (conformal) symmetry is usually quite clear: for example, one may predict and confirm that (the asymptotic behavior of) correlation functions are constrained by conformal symmetry in the claimed theory.  

In this paper, we will always be interested in internal symmetries, rather than spacetime symmetries. Here, the mathematical formalism we use for symmetry in many-body quantum physics is simple and need not  be phrased in terms of correlation functions: Hamiltonian $H$ has an exact internal symmetry group $G$ when one finds a representation $U$ of $G$ that acts on the Hilbert space $\mathcal{H}$, such that $[H,U(g)]=0$ for all $g\in G$.    If a symmetry is emergent, it presumably means that it holds in a restricted set of states (presumably, states with very low energy density), although this is rarely made precise.   To try and make it precise: a natural definition of an emergent symmetry is that the representation $U$ given above \emph{approximately} commutes with the Hamiltonian on a restricted set of (mixed) states $\rho$, for example \begin{equation}
  \mathrm{Re} \left[  \mathrm{tr} \left(\rho \mathrm{e}^{\mathrm{i}Ht}U^\dagger(g) \mathrm{e}^{-\mathrm{i}Ht}U(g) \right)\right] \ge  1 - \left(\frac{t}{\tau}\right)^2 , \label{eq:main_emergent_symmetry}
\end{equation}
where $\tau$ is a time scale associated with the emergent symmetry.  If \eqref{eq:main_emergent_symmetry} holds,  we might hope that $\tau$ can be made to diverge either as energy density vanishes, or the system size diverges, etc.  Intuitively, \eqref{eq:main_emergent_symmetry} says that in the state $\rho$, the symmetry $U(g)$ -- which need not leave $\rho$ invariant --  approximately commutes with time evolution.  This is why we approximately have a symmetry.

In this paper, we will establish that \eqref{eq:main_emergent_symmetry} is an \emph{absolutely robust} property of certain many-body systems, in the following sense.   There is a $q$-local Hamiltonian $H_0$, where $q$ is a finite O(1) number, with an exact symmetry algebra $\lbrace \overline{L}\rbrace$, such that in an extensive number of non-trivial low-energy density states, \eqref{eq:main_emergent_symmetry} holds when time evolution is generated by\begin{equation}
    H = H_0 + \epsilon V,
\end{equation}
for arbitrary few-body perturbation $V$, and sufficiently small $\epsilon$.   Amazingly, we do not need to dress the symmetry algebra $\overline{L}$ based on the details of the perturbation $V$, although as we will see, the dressed symmetries $\overline{L}$ are  non-local.  

The setting where we will establish this fact is where $H_0$ is the commuting stabilizer Hamiltonian whose ground state subspace defines the codespace of a quantum low-density parity-check (LDPC) code with linear confinement \cite{TillichZemor2014HypergraphProduct,LeverrierTillichZemor2015QuantumExpander,Fawzi:2018expander,PanteleevKalachev2022GoodQLDPC,LeverrierZemor2022QuantumTanner}:  a very strong property that, roughly speaking, says any operator acting non-trivially on $s$ qubits raises the energy (of $H_0$) by $\mathrm{\Theta}(s)$.  More accurately, this confinement property holds after modding out by code stabilizers.  We will define all of these concepts precisely in the next section; for now, the reader should keep in mind that this is a very strong energetic constraint on the Hamiltonian.   Although these quantum codes are very exotic many-body physics models, and not realized natively in nature, they are nevertheless useful mathematical playgrounds for exploring the rigorous foundations of statistical mechanics \cite{AnshuBreuckmannNirkhe2023NLTS,Yin:2024jad,YinLucas2025StableLDPC,DeRoeckEtAl2025LDPCStability,Wei:2026kfe}.  Here we again have used these codes to try and formalize intuition about physics.  The formalism that we develop in this paper can also be modified and applied to problems of more direct interest in physics, such as the emergence of continuous translation symmetry in certain fermionic lattice models \cite{lucas2026slowumklappemergentcontinuous}.

There is some prior work in mathematical physics on defining and constructing emergent symmetries along similar lines as us.  For example, in rigorous theories of prethermalization \cite{AbaninEtAl2017Prethermalization}, operators are identified that approximately commute with the Hamiltonian.  In fact, these are statements in \emph{every state} in the Hilbert space, which is stronger than what we are after.  Similar techniques have been applied to (prethermal) many-body localization \cite{deroeck2023rigoroussimpleresultsslow,McDonough:2025pob} as well, following earlier intuitive arguments \cite{LIOMS-log-lightcone,Scardicchio_2016,Scardicchio_2017,prethermal_MBL}.   However, the main setting where emergent symmetries are discussed -- including in the present work -- is closely related to gauge theories and higher-form symmetries, which we now turn to discuss in more detail.

\subsection{Emergent 1-form symmetry in stabilizer quantum codes}
The most robust notion of an emergent symmetry is believed to arise in gauge theories.  Most famously, $3+1$-dimensional weakly-interacting U(1) gauge theory is believed to be absolutely stable as a gapless phase of matter \cite{FradkinShenker1979PhaseDiagrams,FoersterNielsenNinomiya1980Dynamical,FrohlichSpencer1982Massless}.   Unlike in the non-Abelian Yang-Mills gauge theories, there is not believed to be any confinement at sufficiently weak coupling, and a gapless photon should be robust.  There are two ways to think about this robustness.  Firstly, there are no gauge-invariant relevant perturbations that may be added to the Lagrangian $\mathcal{L} =-\frac{1}{4}F^2 + \cdots $, so we expect that the photon cannot be gapped away by a weak perturbation.  From a more modern perspective, electromagnetism has a pair of 1-form symmetries \cite{Gaiotto2015Generalized}.   These 1-form symmetries are believed to be absolutely robust to perturbations \cite{PaceWen2023ExactEmergent,ChermanJacobson2024Emergent}, although a rigorous proof of this is unknown.  

A useful simplification of the problem above is to study discrete lattice gauge theories, such as the toric code.  There are two related reasons for this:  firstly, the toric code is a gapped phase of matter, opening up a very powerful toolkit for analyzing its ground state properties \cite{HastingsWen2005Quasiadiabatic}, which is known to be an absolutely stable phase of matter \cite{BravyiHastingsMichalakis2010Stability,MichalakisZwolak2013Stability,Lavasani:2024fru,LiODeaKhemani2025Thresholds,YinLucas2025StableLDPC,DeRoeckEtAl2025LDPCStability}.  Just like the gauge theories above, these codes have a robust symmetry algebra associated with logical operations on the codespace, which can also be understood as a 1-form symmetry on a more general graph \cite{RakovszkyKhemani2023Gauging}.  Secondly (and not so unrelated), the toric code is a Pauli stabilizer code \cite{CalderbankShor1996,Steane1996}, meaning that we get to bring powerful mathematical tools from quantum error correction to help with the analysis.    The expectation in the literature is that the four-dimensional toric code (or higher) should have a robust emergent symmetry at finite energy density, because there is thermal topological order \cite{Alicki2010ThermalStability,PaceWen2023ExactEmergent,Liu2025InformationTheoretic}: mimicking the process of thermalization with a finite temperature bath protects logical quantum information.   Still, robust quantum information storage under heat bath dynamics is not the same thing as verifying an emergent symmetry under unitary dynamics!  Recent and complementary work \cite{liu2026robustquantummemorythermal,DeRoeck:2026eow,Yin:2026fze} has established the emergence of robust emergent logical symmetry in a broad class of quantum codes with a certain property known as soundness, which roughly guarantees that all low-energy excitations can be associated to few-qubit operators. 

A very related set of problems arises when studying the physics of expander quantum low-density parity-check (LDPC) codes \cite{TillichZemor2014HypergraphProduct,LeverrierTillichZemor2015QuantumExpander,Fawzi:2018expander,PanteleevKalachev2022GoodQLDPC,LeverrierZemor2022QuantumTanner}.  These LDPC codes are not geometrically local in finite dimensions, but are $q$-local:  the codewords are the ground states of a Hamiltonian which contains at most $q$-body interactions.  Moreover, for LDPC codes, each qubit is only involved in a finite number of interactions.   Recently, it has been emphasized \cite{Hong:2024vlr,PlackeEtAl2024TopologicalSpinGlass} that these quantum codes should also preserve quantum information at finite temperature, because like the toric code, at low temperatures the Gibbs state of these LDPC codes sharply condenses around codewords.  Intriguingly, in many of these codes, there is further condensation around many deep local minima (``wells") that are far from every codeword.  This is analogous to the physics of ``replica symmetry breaking" in spin glasses;  in quantum LDPC codes, it arises in an exactly solvable and uniquely quantum setting.   Importantly, these codes do not have soundness, and so the results of \cite{liu2026robustquantummemorythermal,DeRoeck:2026eow,Yin:2026fze} do not apply to many of the typical quantum expander codes.   

A key property of LDPC codes that enable the physics described above is \textbf{linear confinement}:  every small error that acts on $\ell$ qubits raises the energy by at least $\mathrm{O}(\ell)$, so long as $\ell$ is sufficiently small.   Intuitively, then, the thermal stability of LDPC codes is a consequence of a classic Peierls argument:  the number of connected error clusters of size $\ell$ in an LDPC code of $n$ qubits scales as $\mathrm{e}^{\kappa \ell}$ for some constant $\kappa$.  We may then bound the \emph{free energy barrier} to escape configurations close to a codeword (with extensively many small disconnected error clusters perturbing a codeword) as \begin{equation}
    \mathrm{e}^{-\beta F} \sim n \mathrm{e}^{\kappa \ell - \beta \ell },
\end{equation}
schematically.   So long as $\kappa$ is finite (which follows from the LDPC condition) and $\beta$ is sufficiently large -- e.g. we are at low eneough energy density -- whenever $\ell \gg \log n$, we expect that there is a free energy barrier which should protect quantum information.   The existence of these free energy barriers has been established \cite{Hong:2024vlr} for dissipative quantum dynamics that aims to prepare and protect a Gibbs state at inverse temperature $\beta$.   Note that linear confinement is a useful -- though not necessary -- property to establish these free energy barriers; in particular, the 4d toric code does not have linear confinement.

 \subsection{Summary of the proof strategy}
As we highlighted above, in this paper we will establish robust emergent symmetries in quantum LDPC codes with linear confinement.  Let us now give just a few more details about how this works.  

The robust emergent symmetry itself is naturally identified as the dressed logical algebra $\lbrace \overline{L}\rbrace $ \cite{Alicki2010ThermalStability,Chesi:2009woi,Bombin:2012cnq}, characterized by the $4^k-1$ non-trivial logical Pauli strings that act on the $k$ encoded logical qubits of the LDPC code.   To understand the dressed logical algebra intuitively, we first remind the reader that in a quantum stabilizer code, logical Pauli operators are products of $X/Y/Z$ acting on specified qubits:  acting with these operators on a codeword applies a logical transformation to the encoded information, taking us to a (generally distinct) codeword.   Unfortunately, even a single error could corrupt such a transformation -- for example, if the logical operator was $ L = X_1X_2\cdots$ and a codeword was $|\psi\rangle$, if we instead considered $L Z_1 |\psi\rangle = -Z_1 L|\psi\rangle$, we would see that ``excitations" such as $Z_1$ catastrophically destroy the symmetry $L$.  The dressed logical operators avoid this issue:  \begin{equation}
    \overline{L} = \sum_{\text{syndrome }\sigma} (-1)^{f_L(\sigma)} L P_\sigma 
\end{equation}
where $P_\sigma$ projects onto ``syndrome $\sigma$" and $f_L(\sigma)\in\lbrace 0,1\rbrace$.  Although we will explain formally how this works later, in a nutshell the idea is that the projector $P_\sigma$ detects which error (e.g. $Z_1$) is present, and $f_L(\sigma)=1$ when we need to flip the sign of $L$ accordingly.   Then  $\overline{L}Z_1|\psi\rangle = Z_1 \overline{L}|\psi\rangle$ has a chance of being a robust emergent symmetry, so long as we can control the proliferation of $Z_1$-type errors.

\begin{figure}[t]
    \centering
    \includegraphics[width=0.7\linewidth]{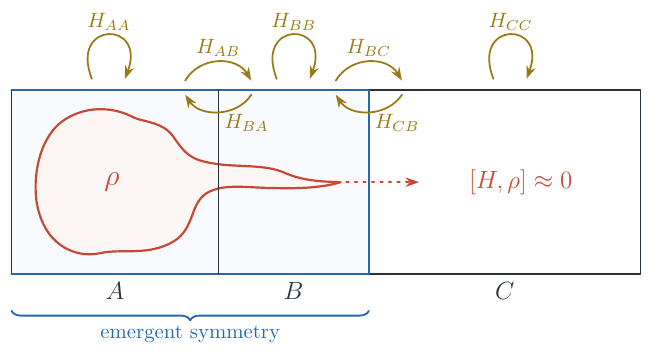}
    \caption{Illustrating the unitary quantum bottleneck theorem: if $\rho$ is a long-lived state in $AB$, where a symmetry is exact (under dynamics restricted to $AB$), then that symmetry is emergent.}
    \label{fig:bottleneck-intro}
\end{figure}

Controlling this proliferation is the hard part of the proof, and is where this paper introduces some new technical methods which may be more broadly useful.  The first observation is quite simple: if we could show that small errors did not proliferate in dangerous ways, then the vast majority of low-energy states in the Hilbert space ought to have small correctable errors, where $\overline{L}$ protects information.  As illustrated in Figure \ref{fig:bottleneck-intro}, we divide up the Hilbert space $\mathcal{H} = A\oplus B\oplus C$, where $A$ contains low-energy states with easily correctable errors (either centered around exact codewords, or around the deep local minima described earlier);  $B$ contains errors which are about-to-be too large to control (this is the free energy bottleneck); $C$ contains the remainder.   If $H_{AC}=0$, i.e. we must pass through the bottleneck under unitary dynamics, and we can construct an ensemble of states $\rho$ which is nearly invariant in $AB$:  $[H,\rho]\approx 0$ and $\mathrm{tr}(P_B\rho) \ll \mathrm{tr}(P_A\rho)$ with $\mathrm{tr}(P_C\rho)=0$, then so long as the logical symmetry $\overline{L}$ is preserved inside of $A$ and $B$, the logical symmetry will be emergent, even though it does not commute with $H$:  $[\overline{L},H] = [\overline{L},H_{BC}+H_{CB}+H_{CC}] \ne 0$.  

\begin{figure}[t]
    \centering
    \includegraphics[width=0.8\linewidth]{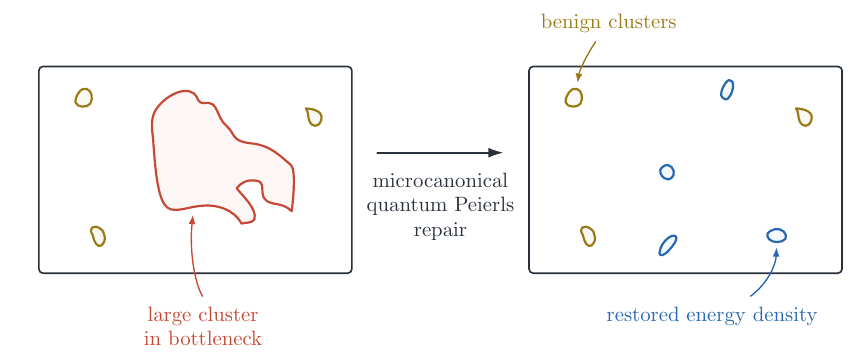}
    \caption{A ``microcanonical" version of the Peierls argument:  if a state has an unusually-connected cluster of excitations, then there are far more states at a similar energy density that can be found by distributing that energy among many smaller clusters.  This implies that the vast majority of low energy states do not have large clusters of errors, and therefore are not in the bottleneck.}
    \label{fig:peierls-intro}
\end{figure}

The second observation is illustrated in Figure~\ref{fig:peierls-intro}.  We show that a typical low-energy density state $\rho$ supported in $AB$ is concentrated in $A$ -- away from the bottleneck -- by a quantum generalization of the Peierls argument.   Since we are interested in establishing the stability of a broader class of states than thermal states, we do not wish to apply the textbook Peierls argument, and instead adopt a ``microcanonical generalization": we show that the fraction of dangerous states in the bottleneck must be small because the large energy concentrated in large clusters can be more equitably distributed among many smaller clusters (leading to many more independent states in the Hilbert space).  While this would classically be fairly straightforward, it is significantly more subtle in quantum systems, where we need to worry about destroying quantum coherences when applying these repair maps.  We develop a quantum channel that ``softly" repairs these large clusters in a way that provably lowers the average energy in any input state.

 Although this paper has focused on the question above involving emergent symmetry in quantum LDPC codes, we expect that the general strategy for identifying emergent symmetries outlined here could have further applications.  An obvious potential extension is to improve the description of slow dynamics in the symmetry-broken phase of gapless magnets such as random bond quantum Ising models, following \cite{Yin:2026wbg}.   More intriguingly, we hope it is possible to use these ideas to develop a rigorous formalism for emergent symmetries in many-body quantum models on the lattice where the emergent charges have large but finite (system-size independent) lifetimes, and to report on such progress in future work.  Inspiration for such generalizations may be found in a recent rigorous theory of metastable quantum states \cite{Yin:2024hjm}.
 
 \subsection{Relationship of this paper to earlier work}
Let us now discuss the relationship between our work and the prior literature.

Perhaps the most direct comparison is to \cite{PaceWen2023ExactEmergent}, which proposed the notion of ``exact emergent symmetries" that might apply to ``IR states" of certain many-body systems, including gauge theories.  In that work, the authors proposed the existence of a quasilocal unitary $U$ that rotates not only the gapped/degenerate ground state subspace of $H_0$ to the ``ground state" subspace\footnote{Strictly speaking, the ground state of $H$ is unique, but there is an exponentially small gap in code distance between the states in this rotated subspace.} of $H$, but that also acts similarly on the excited state subspace.   In short, we \emph{do not} construct such a unitary $U$, and it is not obvious that it could even exist.  The main subtlety is that there are many very low-energy (but excited) states and different choices of such states can violate different checks, loosely speaking:  there is simply not enough Hilbert space available where all (rotated) checks are satisfied to fit the low-energy sector of the theory.  We cannot prove that \eqref{eq:main_emergent_symmetry} is obeyed by any local 1-form symmetry generators.  In contrast, we can establish \eqref{eq:main_emergent_symmetry} for the dressed logical algebra.   There is an emergent symmetry in that information is recoverable in principle -- however, in a quantum code, the recovery of this information requires a sufficiently non-local operation to clean up all error clusters nearby the candidate logical representative; see also \cite{Liu2025InformationTheoretic,Coane:2026sfd}.

There is a much older literature on the thermal stability of quantum phases using the spacetime cluster expansion, where one argues that $\mathrm{tr}(\mathrm{e}^{-\beta H})$ is, loosely speaking, similar to $\mathrm{tr}(\mathrm{e}^{-\beta H_0})$.  This technique has been applied to the stability of classical magnets perturbed by quantum fluctuations \cite{Ginibre1969,Robinson1969,DattaFernandezFrohlich1996,BorgsKoteckyUeltschi1996} as well as to intrinsically quantum lattice gauge theories \cite{FrohlichSpencer1982Massless}; in each case, the robustness of the original phase was shown, in this sense.  There is, of course, also the recent work on emergent logical symmetries in codes with soundness \cite{liu2026robustquantummemorythermal,DeRoeck:2026eow,Yin:2026fze}, which generalizes these techniques to quantum codes. In this paper, we use a completely different mathematical technique. One advantage to our approach is that it applies to states which are explicitly not thermal, since our approach is based on bottleneck theorems for real-time dynamics.   A second advantage is that our approach may generalize to metastable states like false vacua \cite{Yin:2024hjm}, which have a long but finite lifetime and are negligible contributions to an overall partition function.

Finally, we note that there has been prior work on the robustness of classical gauge theories with emergent higher-form symmetries \cite{PoulinMelkoHastings2019SelfCorrection,Stahl2026SlowMixing,Thorngren2026GaugeAveraging}.  One important conceptual difference between these works and ours is that the stability in these models relies on thermal fluctuations; the ground states are certainly \emph{not} stable.  In contrast, in quantum LDPC codes, we will see that emergent symmetries are robust all the way down to zero/subextensive energy density above the ground state, as one might anticipate from the rigorous stability of the ground states of such codes \cite{BravyiHastingsMichalakis2010Stability,MichalakisZwolak2013Stability,Lavasani:2024fru,LiODeaKhemani2025Thresholds,YinLucas2025StableLDPC,DeRoeckEtAl2025LDPCStability}.  Also, the main condition (check soundness) needed for the absolute stability of these ground states, is not required for stability of the emergent symmetry on long time scales, at finite energy density.

 \section{Review of quantum LDPC expander codes}\label{sec:code}
 In this section we summarize the useful properties of the systems of interest.  All of the results in this section are either directly explained in earlier work or are trivial extensions thereof.
 \subsection{Quantum LDPC codes}
 \begin{defn}[Quantum LDPC Pauli stabilizer code]\label{def:code}
 Define the $n$-qubit Pauli group \begin{equation}
     \mathcal{P}_n := \lbrace \pm 1, \pm \mathrm{i}\rbrace \times \lbrace I, X,Y,Z\rbrace^{\otimes n}.
 \end{equation}
     Let $\mathcal{S}$ be an Abelian subgroup of $\mathcal{P}_n$, containing only Hermitian operators, with $-I\notin \mathcal{S}$.   $\mathcal{S}$ is called the \textbf{stabilizer group} of a \textbf{Pauli stabilizer code}.  Let $\mathcal{S}$ be generated by \begin{equation}
         \mathcal{S} = \langle S_1,\ldots, S_m\rangle 
     \end{equation}
     where the maximum weight (number of non-$I$ Paulis) of each $S_j$ is $\Delta_{\mathrm{C}}$.  We denote the weight of a Pauli string $S$ by $|S|$.   Suppose that any given qubit $i$ has a non-$I$ Pauli in at most $\Delta_{\mathrm{B}}$ of the generators $S_j$.  Then we say that $\langle S_1,\ldots, S_m\rangle $ is a \textbf{quantum $(\Delta_{\mathrm{B}},\Delta_{\mathrm{C}})$-LDPC code}.   The \textbf{codespace} $\mathcal{C}$ is the ground state subspace of the Hamiltonian \begin{equation}
         H_0 := \sum_{j=1}^m \frac{I-S_j}{2}.
     \end{equation}
 \end{defn}
 \noindent A standard result shows that: \begin{prop}
     The codespace contains an integer $k \ge 0$ of logical qubits: \begin{equation}
         \dim(\mathcal{C}) = 2^k.
     \end{equation}
 \end{prop}
 \begin{defn}[Code distance]
    Let $C(\mathcal{S})$ denote the centralizer of the stabilizer group in the Pauli group.  A \textbf{logical operator} $L$ is an element of $C(\mathcal{S})\setminus \mathcal{S}$.  The \textbf{code distance} $d$ of a quantum code is defined as the smallest weight of a logical: \begin{equation}
        d := \min_{L\in C(\mathcal{S})\setminus\lbrace \pm I, \pm \mathrm{i}I\rbrace \times\mathcal{S}} |L|.
    \end{equation}
 \end{defn}
  \begin{defn}[Equivalence relation and reduced weight]
     Define an equivalence relation on Pauli strings: \begin{equation}
         Q\sim Q^\prime \text{ if and only if } QQ^\prime \in \lbrace \pm I, \pm \mathrm{i}I\rbrace \times \mathcal{S}.
     \end{equation}
     We will often implicitly use this equivalence relation in what follows. Given any Pauli string $Q$, its reduced weight is defined as \begin{equation}
         |Q|_{\text{red}} := \min_{Q^\prime \sim Q} |Q^\prime |.
     \end{equation}
 \end{defn}

 It is often useful to divide up the Hilbert space in terms of the \textbf{syndrome} $\sigma$, namely the eigenvalues of all the stabilizers.  \begin{defn}[Syndromes]
     Define the syndrome projector \begin{equation}
         P_\sigma := \prod_{j=1}^m \frac{I+\sigma_j S_j}{2}
     \end{equation}
     onto the subspace where \begin{equation}
         S_j P_\sigma = \sigma_j P_\sigma.
     \end{equation}
     We can equivalently represent the syndrome $\sigma$ as a vector with $\pm 1$ entries, or a subset of the set $\lbrace 1,\ldots, m\rbrace$ of possible syndromes (tracking the $-1$ entries).  We can ``add" syndromes by the symmetric difference of the subsets, equivalently componentwise multiplication of the entries: \begin{equation}
         (\sigma\triangle \sigma^\prime)_j := \sigma_j\sigma_j^\prime .
     \end{equation}  The weight of a syndrome $|\sigma|$ corresponds to the number of flagged syndromes, i.e. \begin{equation}
         H_0 P_\sigma := |\sigma| \cdot P_\sigma .
     \end{equation}
     Lastly, we define the syndrome of an Pauli string $\sigma(Q)$ by: \begin{equation}
         S_jQ = \sigma_j(Q) \cdot QS_j.
     \end{equation}
 \end{defn}  \noindent Note that if some of the $S_j$ are redundant generators of $\mathcal{S}$, then some elements of the syndrome $\sigma_j$ are similarly redundant.

For the discussion that follows, it will be useful to introduce the notion of an interaction graph $\mathcal{G}$ induced by the stabilizer generators $\langle S_1,\ldots, S_m\rangle$: 
\begin{defn}[Interaction graph]\label{def:interaction_graph}
    Let $\mathcal{G} =(\mathcal{V},\mathcal{E})$ denote a graph whose vertices are the qubits $\mathcal{V} := \lbrace 1,\ldots, n\rbrace$.   $(v,v^\prime)\in\mathcal{E}$ if and only if there exists a stabilizer generator $S_j$ such that there is a non-trivial ($X/Y/Z$) Pauli on both $v$ and $v^\prime$ in $S_j$.
\end{defn}
\noindent We state the following straightforward result without proof:
\begin{prop} \label{prop:max-degree}
    The maximum degree of any vertex in $\mathcal{G}$ is \begin{equation}
        \max_{v} \lbrace \text{edges connected to }v\rbrace \le \Delta_{\mathrm{B}}(\Delta_{\mathrm{C}}-1) =: z \ge 2.
    \end{equation}
\end{prop}
\noindent There is also an analogous construction for checks $S_j$: \begin{defn}[Syndrome interaction graph]
    Let $\widetilde{\mathcal{G}} = (\widetilde{\mathcal{V}},\widetilde{\mathcal{E}})$ denote a graph whose vertices are the checks $\lbrace 1,\ldots, m\rbrace$.  $(j,j^\prime)\in\widetilde{\mathcal{E}}$ if and only if some qubit $v$ has a non-trivial Pauli in both $S_j$ and $S_{j^\prime}$.
\end{defn}

Finally, the following simple proposition will prove useful for us in what follows:
\begin{prop}[Reduced weight of a restricted operator] \label{prop:restricted_reduced}
    Suppose $Q$ is reduced weight in its stabilizer-equivalent class of Pauli strings.  Let $D\subset \mathcal{V}$ be a subset of qubits, with $Q = Q_DQ_{D^{\mathrm{c}}}$ expressed as its product supported on $D$ and its complement.  Then $Q_D$ is reduced weight as well.
\end{prop}
 \begin{proof}
     Suppose the assertion is false, and $Q_D\sim Q_DS$ for $S\in \mathcal{S}$ while $Q_DS$ has lower weight.  Then \begin{equation}
         |QS| = |Q_{D^{\mathrm{c}}}Q_DS| \le |Q_{D^{\mathrm{c}}}| + |Q_DS| < |Q_{D^{\mathrm{c}}}|+|Q_D|= |Q|,
     \end{equation}
     which is a contradiction with our assumptions.
 \end{proof}
 
 \subsection{Logical symmetry algebra}
By construction, we observe that for any operator $Q\in C(\mathcal{S})$, $[H_0, Q] = 0$.   Therefore, every element of the centralizer is a symmetry operator of the Hamiltonian $H_0$, when we interpret $H_0$ as a quantum mechanical system.    A particularly important subgroup is the \textbf{dressed logical symmetry algebra} \cite{Alicki2010ThermalStability,Chesi:2009woi,Bombin:2012cnq} defined below.
\begin{defn}[Dressed logical symmetry algebra]\label{def:dressed_logical}
    Let $L$ be a logical representative operator.   We define the \textbf{dressed logical} \begin{equation}
        \overline{L} := L \sum_\sigma \eta_\sigma(L) P_\sigma .
    \end{equation}
    Here $\eta_\sigma(L) \in \lbrace \pm 1\rbrace$ is defined as follows: given any Pauli string $Q_\sigma$ such that $P_\sigma Q_\sigma P_0 \ne 0$ (here $P_0$ represents the projector onto the codespace), we choose $\eta_\sigma(L)$ to track whether $L$ commutes or anticommutes with $Q_\sigma$: \begin{equation}
        Q_\sigma^\dagger  L Q_\sigma = \eta_\sigma(L) L  . \label{eq:eta_sigma_def}
    \end{equation}
     Note that the same $Q_\sigma$ must be used for dressing each $L$.  We pick $Q_\sigma$ to be reduced weight among all Paulis with the same syndrome, and to be compatible with each other in the sense that for all $\sigma$ and $\sigma^\prime$: \begin{equation}
    P_0 Q_{\sigma}Q_{\sigma^\prime} P_0 = \delta_{\sigma \sigma^\prime} P_0  \label{eq:non-degenerate-errors}
    \end{equation}
    along with $P_0 Q_{\sigma_1}Q_{\sigma_2}Q_{\sigma_3}P_0 = \mathbb{I}[\sigma_1\triangle \sigma_2 = \sigma_3] P_0 $.
    This ensures that acting with $Q_\sigma$ does not introduce any undetectable logical errors.  Note that we could also change $Q_\sigma \rightarrow SQ_\sigma $ without affecting any results, so long as $S\in\mathcal{S}$. 
\end{defn}
\noindent  From the perspective of error correction, $\eta_\sigma(L)$ essentially plays the role of a Pauli frame tracking phase -- we can protect logical information by not correcting a detected error $Q_\sigma$, but rather by keeping track of all the phases $\eta_\sigma(L)$ for every logical.
\begin{prop}
    The dressed logical $\overline{L}$ is a symmetry of $H_0$: \begin{equation}
        [H_0,\overline{L}] = 0.
    \end{equation}
\end{prop}
\begin{proof}
    Follows immediately from $[H_0,L]=[H_0,P_\sigma] = [H_0, S_j]=0$.
\end{proof}

The main result of this paper is that $\overline{L}$ is an \textbf{approximate, emergent symmetry} of (a vast majority of) the low-energy states of the perturbed Hamiltonian $H$, introduced in Definition \ref{def:perturbed_H}.  To understand this notion of an emergent symmetry, it can be useful to think about a formal decoding isometry, dependent only on the choice of code $H_0$: 
\begin{defn}[Encoding isometry]\label{def:isometry}
Let $\sigma$ be one of the $2^{n-k}$ admissible syndromes, and let $\mathcal{C}$ denote the codespace (Definition \ref{def:code}).  Let $\mathcal{E}:(\mathbb{C}^2)^k \rightarrow \mathcal{C}$ denote an isometry from a ``bare logical" space into the encoded logical subspace of the code.  Using the same $Q_\sigma$ as Definition \ref{def:dressed_logical}, define the unitary \textbf{encoding isometry} \begin{equation}
    W \left( |\phi\rangle \otimes |\sigma \rangle \right) := Q_\sigma \mathcal{E}|\phi\rangle.
\end{equation} 
As such, we have the useful identity \begin{equation}
    W^\dagger P_\sigma W = I\otimes |\sigma\rangle \langle \sigma|.
\end{equation}
Given a logical operator $L$, define the unencoded logical operators \begin{equation}
    \widetilde{L} := \mathcal{E}^\dagger L \mathcal{E}.
\end{equation}
\end{defn}
\begin{prop}\label{prop:W-on-L}
    The following identity holds: \begin{equation}
        W^\dagger \overline{L} W = \widetilde{L} \otimes I.
    \end{equation}
\end{prop}
\begin{proof}
    Consider the action of both sides on $|\phi\rangle \otimes |\sigma\rangle$.    On the left, we have \begin{align}
        W^\dagger \overline{L}Q_\sigma \mathcal{E}|\phi\rangle &= \eta_\sigma(L)W^\dagger LQ_\sigma  \mathcal{E}|\phi\rangle = W^\dagger Q_\sigma L  \mathcal{E} |\phi\rangle =W^\dagger Q_\sigma  \mathcal{E} \widetilde{L}|\phi\rangle =  \widetilde{L}|\phi\rangle \otimes |\sigma \rangle.
    \end{align}
    On the right, we also have $(\widetilde{L}|\phi\rangle ) \otimes |\sigma\rangle $. 
\end{proof}
\begin{cor}\label{cor:W-on-L}
    If any operator $A$ obeys $[A,\overline{L}]=0$ for all logicals, then $W^\dagger A W = I \otimes \widetilde{A}$.
\end{cor}
\begin{proof}
    Follows from Schur's Lemma and Proposition \ref{prop:W-on-L}.
\end{proof}

 \subsection{Linear confinement}
The key technical property of codes that will enable our main result is a code property known as linear confinement:   \begin{defn}[Linear confinement]\label{def:confinement}
    A code with $n$ physical qubits has $(\eta,\ell)$-linear confinement if, for every Pauli string with $|Q|_{\text{red}} \le \ell$, \begin{equation} \label{eq:def_linear_confinement}
        |\sigma(Q)| \ge \eta |Q|_{\text{red}}.
    \end{equation}
\end{defn}
\noindent Notice that we must take $\ell <d$, since for any logical operator $L$, $|\sigma(L)|=0 $ while $|L|_{\text{red}} \ge d$ by definition.  Similarly, we must take $\eta < \Delta_{\mathrm{B}}$ (this is not a tight bound).  The principled fact that there exist codes \cite{TillichZemor2014HypergraphProduct,LeverrierTillichZemor2015QuantumExpander,Fawzi:2018expander,PanteleevKalachev2022GoodQLDPC,LeverrierZemor2022QuantumTanner} for which these constants can be O(1) will suffice for this paper.  In the literature, one often replaces $\ell$ with the ratio $\ell/d$ directly when discussing linear confinement; however, for our purposes, it will be nicer to work with $\ell$.

It is often extremely helpful to boost the linear confinement property to disconnected clusters of errors, as long as each cluster is disconnected with respect to the graph $\mathcal{G}$ from Definition \ref{def:interaction_graph}.  This follows from the following simple observation: 
\begin{defn}[Easily correctable error]\label{def:easily-correctable}
     Consider a partition $A := A_1\sqcup \cdots \sqcup A_m \subset \mathcal{G}$ of disconnected vertices, with each subset $A_i$ connected on the graph $\mathcal{G}$ and obeying $|A_i| < \ell$.  An error $Q$ is $\ell$-easily correctable if it acts non-trivially only on the qubits in $A$ (for some such $A$).
 \end{defn}
 \begin{prop}[Linear confinement for easily correctable errors]\label{prop:cluster_correction}
    Let $Q$ be an $\ell$-easily correctable error.  The syndrome obeys \begin{equation}
        \sigma(Q) = \bigsqcup_{a=1}^m \sigma(Q_a). \label{eq:disjoint_syndrome}
    \end{equation}
    $\sigma(Q_a) \cap \sigma (Q_{a^\prime}) = \emptyset$ if $\alpha \ne \alpha^\prime$.  The linear confinement bound \eqref{eq:def_linear_confinement} holds for $Q$, even if $|Q|_{\text{red}}>\ell$. 
\end{prop}
\begin{proof}
    Since $Q_a$ has weight $<\ell$, linear confinement  \eqref{eq:def_linear_confinement} holds for each $Q_a$.  Moreover, if $\sigma(Q_a)$ and $\sigma(Q_{a^\prime})$ were not disjoint, then some error vertex in $\alpha$ would be adjacent to an error vertex in $a^\prime$, as they are connected through at least one check is contained in $\sigma(Q^\prime_a)\cap \sigma(Q^\prime_{a^\prime})$.  Since the syndromes are disjoint, \eqref{eq:def_linear_confinement} follows for the entire error from \eqref{eq:disjoint_syndrome}.
\end{proof}

\begin{defn}[$\alpha$-dense error]
    Pick $0<\alpha \le 1$.  For Pauli string $Q$, if there exists connected $C\subset \mathcal{V}$ with $|C|\ge \ell$, for which $|\mathrm{supp}(Q) \cap C| \ge \alpha |C|$, we say that $Q$ is $\alpha$-dense.
\end{defn}

\begin{prop}[Repairs for $\alpha$-dense clusters] \label{prop:confinement_dense}
Let $Q$ be an $\ell$-easily correctable error, not necessarily reduced.  For any $0<\alpha<1$, at least one of the following holds.  (\emph{1}) There exists a stabilizer equivalent $\widetilde{Q} \in Q\mathcal{S}$ such that $\widetilde{Q}$ is not $\alpha$-dense.  (\emph{2}) There exists a connected $C$ with $|C|\ge \ell$ and a Pauli string $R$ with $\mathrm{supp}(R)\subseteq C$ and $\sigma(R)\subseteq \sigma(Q)$, such that \begin{equation}
    |\sigma(Q)|  - |\sigma (RQ)| \ge \eta \alpha |C|.  \label{eq:etaalphaC}
\end{equation}
\end{prop}
\begin{proof}
Since $Q$ is $\ell$-easily correctable, we can write \begin{equation}
    Q = \prod_{a=1}^m Q_a
\end{equation}
as a product of disjoint clusters with $\mathrm{supp}(Q_a)< \ell $.  Now consider a reduced weight representative $\widetilde{Q}_a$ of each $Q_a$ and write \begin{equation}
    \widetilde{Q} = \prod_{a=1}^m \widetilde{Q}_a := \prod_{a^\prime = 1}^{m^\prime} \widetilde{Q}_{a^\prime}.
\end{equation}
In the second step, we have further decomposed each $\widetilde{Q}_{a}$ into connected components $\widetilde{Q}_{a^\prime}$. 
If $\widetilde{Q}$ does not satisfy condition (\emph{1}), then there exists a connected $C\subset \mathcal{V}$ with $|C|\ge \ell$ such that $|\mathrm{supp}(\widetilde{Q}) \cap C|\ge \alpha |C|$ by definition.  Consider a maximal such choice of $C$, which will include the union of all the supports of $\widetilde{Q}_{a^\prime}$ for $a^\prime\in A\subset [m^\prime]$, along with possibly additional vertices needed to ensure connectivity of $C$.  Choose \begin{equation}
    R := \prod_{a^\prime \in A}\widetilde{Q}_{a^\prime}.
\end{equation} Then using Definition \ref{def:confinement} along with the disjointness of the syndromes (both between original factors $\widetilde{Q}_a$ and the further-refined $\widetilde{Q}_{a^\prime}$), \begin{align}
    |\sigma(\widetilde{Q})| - |\sigma(R\widetilde{Q})| = \sum_{a^\prime \in A}|\sigma(\widetilde{Q}_a)| \ge \eta\sum_{a\in A}|\widetilde{Q}_a| = \eta |\mathrm{supp}(\widetilde{Q})\cap C| \ge \eta \alpha |C|,
\end{align} 
which is \eqref{eq:etaalphaC}.
\end{proof}

Finally, we point out that linear confinement is not possible in finite dimensions: see e.g. \cite{RakovszkyKhemani2023Gauging}.
 \begin{prop}\label{prop:expander-needed}
     Consider any quantum code where the stabilizers $S_j$ are spatially local (as measured by a flat/Euclidean metric) in $D$ spatial dimensions, for any finite $D$.  Then if the code distance $d$ is sufficiently large, there is no $(\eta,\ell)$-linear confinement for any fixed $\eta>0$ and $\ell(n) = \omega(1)$. 
 \end{prop}
 \begin{proof}
     Suppose that any stabilizer generator $S_j$ obeys \begin{equation}
         \mathrm{diam}(\mathrm{supp}(S_j)) \le s,
     \end{equation}
     for some O(1) constant $s$.  Let $B_r$ be a ball of radius $r$ centered around any qubit in $\mathrm{supp}(L)$, with $|B_r| < \ell$, and let $L_r$ denote a reduced-weight logical Pauli  $L$ restricted to $B_r$.  For $r<r^\prime$, we define ball $B_{r^\prime}\subset B_r$ and restricted logical $L_{r^\prime}$ similarly. 

     Observe that any violated checks touch qubits in the reduced $L_r$ within distance $s$ of the boundary.  Therefore, \begin{equation}
         \Delta_{\mathrm{B}}(|L_r|-|L_{r-s}|) \ge \eta |L_r|.
     \end{equation}
     This equation requires \begin{equation}
         |L_r| \ge \frac{\Delta_{\mathrm{B}}}{\Delta_{\mathrm{B}}-\eta}|L_{r-s}| \ge \left(\frac{\Delta_{\mathrm{B}}}{\Delta_{\mathrm{B}}-\eta}\right)^{\lfloor r/s\rfloor }.
     \end{equation}
     But by definition, $|B_r| \le \mathrm{O}(r^D)$ in $D$ spatial dimensions, which is a contradiction.  Therefore we cannot have $\eta>0$.  
 \end{proof}
 \subsection{Complex energy landscape}
 Typical codes with linear confinement are expander codes, and many of them turn out to have a rather complex energy landscape \cite{Hong:2024vlr,PlackeEtAl2024TopologicalSpinGlass,Montanari:2006bethe,PlackeEtAl2025ExpansionSpinGlass}, reminiscent of 1-RSB spin glasses.   This is particularly striking in codes where the generating set $\mathcal{S} = \langle S_1,\ldots, S_m\rangle$ has no redundant stabilizers.  Then it is straightforward to show from linear algebra that every possible syndrome $\sigma$ is realizable.  Now, suppose that one can show that the code is $(\eta,\ell)$-linear confining with $\eta>1$ and a suitably large $\ell$.   Any syndrome $\sigma$ with $|\sigma|=1$ cannot be realized by a small reduced error with $|Q|_{\text{red}}\le \ell$, as this would violate \eqref{eq:def_linear_confinement}.   Therefore, there must be a large reduced error $Q$ that nevertheless violates only a single check \cite{Hong:2024vlr,PlackeEtAl2024TopologicalSpinGlass,PlackeEtAl2025ExpansionSpinGlass}!   
 
 Rather than use the imprecise language of replica symmetry breaking, we can in fact use linear confinement to make precise statements about the shape of the energy landscape.   Of particular interest to us will be the error configurations that continue to obey a form of linear confinement in the new clusters.  To quantify this, we introduce the following definition:
 \begin{defn}[Good syndrome] \label{def:good-syndrome}
 We say that $\sigma$ is a $(\zeta,\ell)$-good syndrome if for every connected set of qubits $C$ with $|C|\ge \ell$, \begin{equation}
     |\sigma \cap \partial C| \le \zeta |C|,
 \end{equation}    
 where $\partial C$ denote the set of syndromes that can overlap with any qubits in $C$.
 \end{defn}

\begin{figure}[t]
    \centering
    \includegraphics[width=\linewidth]{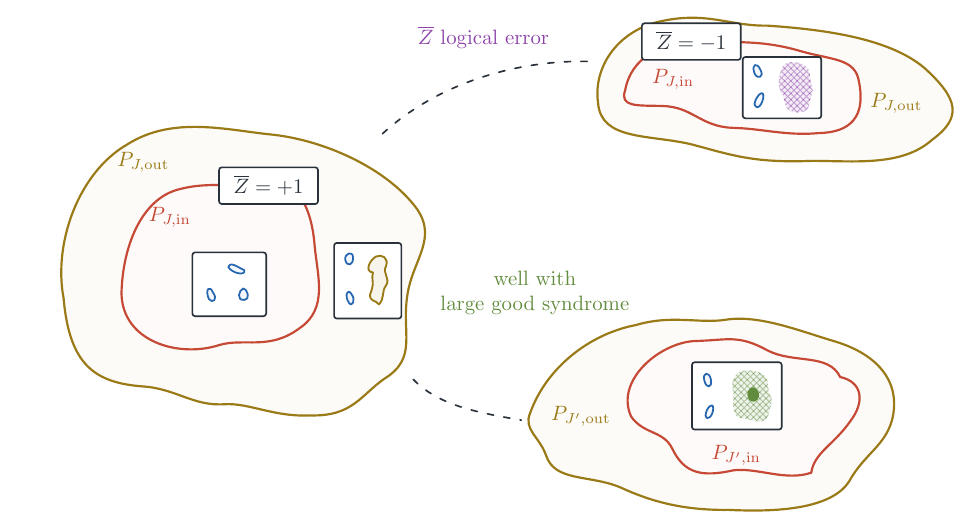}
    \caption{Illustration of the inner and outer bottleneck sets for multiple wells $J$ and $J^\prime$, introduced in Definition \ref{def:well}.  The black boxes give an artist's rendition of the syndrome of a state in this part of the Hilbert space, with colored regions depicting violated checks. The outer bottleneck set contains large/dense correctable errors.  After leaving the bottleneck set, we may either enact a logical error (depicted in purple) or enter a distinct well around a different good syndrome (depicted in green).  The cross-hatched purple/green regions denote large errors with no/good syndrome.}
    \label{fig:bottleneck}
\end{figure}

The complex energy landscape described above has many energetic bottlenecks, which we would like to quantitatively characterize.   
 Intuitively, the bottleneck set should correspond to error configurations that are dangerously close to leaving the regime of linear confinement around a good syndrome:  in the regime of linear confinement, we can be confident that we will not introduce any logical errors, since the code distance $d>\ell$.   To be a bit more precise:  from Proposition~\ref{prop:confinement_dense}, we actually only care about errors that are $\alpha$-dense on a scale comparable to the linear confinement scale $\ell$, with $\alpha =\frac{1}{2}$.  The reason that $\alpha=\frac{1}{2}$ is important is as follows: if $L$ is a logical operator of the code, and we can write the non-trivial Paulis in $L = L_1L_2$ with $|L_1|\ge |L_2|$, then if we saw the error $L_1$, we may erroneously think the smaller error $L_2$ was more likely, and attempt to correct for $L_2$ instead.  Most crucially for our purposes, we did not (and should not) have asserted anything about the connectivity of the qubits assigned to $L_1$ vs. $L_2$.   With these observations in mind, we now introduce the following \textbf{two} bottleneck sets: 
 \begin{defn}[Bottleneck sets]\label{def:bottleneck_set} 
 Pick $0<\alpha_{\mathrm{in}}<\alpha_{\mathrm{out}}<\frac{1}{2}$, and pick numbers $b < \ell $ (we will usually take $b\sim \ell$).   Define the following sets of \textbf{outer/inner errors}: 
 \begin{subequations}
         \begin{align}
             \mathcal{X}_{\mathrm{out}} := \lbrace E \in \mathcal{P}_n : |\mathrm{supp}(E) \cap C| \le \alpha_{\mathrm{out}}|C| + b \text{ for connected } C\subset\mathcal{V} \text{ with } |C|\ge \ell \rbrace, \label{eq:X-out} \\
             \mathcal{X}_{\mathrm{in}} := \lbrace E \in \mathcal{P}_n : |\mathrm{supp}(E) \cap C| \le \alpha_{\mathrm{in}}|C| \text{ for connected } C\subset\mathcal{V} \text{ with } |C|\ge \ell  \rbrace. \label{eq:X-in}
         \end{align}
     \end{subequations}
     The bottleneck sets are then the subsets of syndromes corresponding that can be flagged by errors in the outer/inner sets above: \begin{subequations}
         \begin{align}
             \mathcal{B}_{\mathrm{out}} := \sigma(\mathcal{X}_{\mathrm{out}}), \\
             \mathcal{B}_{\mathrm{in}} := \sigma(\mathcal{X}_{\mathrm{in}}).
         \end{align}
     \end{subequations}
     The nature of the two bottlenecks $\mathcal{B}_{\mathrm{out}}$ and $\mathcal{B}_{\mathrm{in}}$ is sketched in Figure \ref{fig:bottleneck}. 
 \end{defn}

 Note that some pure stabilizers are not included in $\mathcal{X}_{\mathrm{out}}$.  This does not cause problems because the \emph{syndrome} corresponding to this large operator is contained in $\mathcal{B}_{\mathrm{out}}$.  As usual in error correction, we are content with any reduced-weight representative being accounted for.  In the later discussion we will sometimes find it useful to introduce the further notation \begin{equation}
     \alpha_{\mathrm{max}} := \alpha_{\mathrm{out}} + \frac{b}{\ell}. \label{eq:alphamax_def}
 \end{equation}

  \begin{prop}[Perturbations pass through the outer bottleneck]
      A $q$-local operator $V$ obeys \begin{equation}
          (I-P_{J,\mathrm{out}})VP_{J,\mathrm{in}} = 0
      \end{equation}
      as long as \begin{equation}
          q \le (\alpha_{\mathrm{out}} - \alpha_{\mathrm{in}})\ell + b. \label{eq:q_stay-in-well}
      \end{equation}
  \end{prop}
  \begin{proof}
     Let $E \in \mathcal{X}_{\mathrm{in}}$; we need to check that for any Pauli $Q$ with $|Q| \le q$ (i.e. it can show up as a term in $q$-local $V$), that $EQ\in \mathcal{X}_{\mathrm{out}}$.  If this condition was false, then suppose $C$ was the critical set violating \eqref{eq:X-out} on $EQ$ but obeying \eqref{eq:X-in} on $E$.   We have that \begin{equation}
       \alpha_{\mathrm{in}}|C| \ge | \mathrm{supp}(E)\cap C| \ge  |\mathrm{supp}(EQ)\cap C| -q \ge \alpha_{\mathrm{out}}|C|+b-q,
     \end{equation}
     which is a contradiction with \eqref{eq:q_stay-in-well}.  Note that we did not need to worry about ``merging" clusters in this proof, due to the structure of Definition \ref{def:bottleneck_set}. 
  \end{proof}

   \begin{defn}[Wells]\label{def:well}
     Let $\sigma$ be a $(\zeta,\ell)$-good syndrome.  Define a \textbf{well} $J(\sigma)$ -- usually just denoted with $J$ henceforth --  as the subset of all syndromes \begin{equation}
         J := \sigma \triangle \mathcal{B}_{\mathrm{out}}.
     \end{equation}
     Define the projectors \begin{subequations}
         \begin{align}
             P_{J,\mathrm{out}} &:= \sum_{\tau \in \mathcal{B}_{\mathrm{out}}} P_{\sigma \triangle \tau}, \\
             P_{J,\mathrm{in}} &:= \sum_{\tau \in \mathcal{B}_{\mathrm{in}}} P_{\sigma \triangle \tau}.
         \end{align}
     \end{subequations}
     When clear from context we will often just write $P_{\mathrm{out}}$ and $P_{\mathrm{in}}$ for simplicity.
 \end{defn}
 
  A priori, it may not be the case that a code has more than one well.   However,  many quantum expander LDPC codes in fact have exponentially many wells in $n$, so it is interesting to allow our formalism to handle all of these wells.  We now explain these earlier results in our formalism.  In particular, we will rule out that the wells $J$ can slowly form an overlapping web that encompasses all low-energy states, so long as suitable parameters are defined by the user. 
   \begin{prop}\label{prop:2b-ell}
      Suppose $\tau = \sigma(Q)$ and $\tau^\prime = \sigma(Q^\prime)$ have overlapping wells:  $J(\tau)\cap J(\tau^\prime)\ne \emptyset$.  Then if $Q\propto RQ^\prime$ and \begin{equation}
          2b < (1-2\alpha_{\mathrm{out}})\ell, \label{eq:2b-ell-inequality}
      \end{equation} 
      $R$ is $\ell$-easily correctable.
  \end{prop}
  \begin{proof}
      Suppose $R$ was not $\ell$-easily correctable:  then there is a connected subset $C\subset \mathcal{V}$ with $|C|=\ell$ on which $R$ acts.  Now, suppose that $\sigma(E_1 Q) = \sigma(E_2Q^\prime)$ with $E_1,E_2\in \mathcal{X}_{\mathrm{out}}$.  Notice that since $E_1E_2 \propto R$,  \begin{equation}
          \ell = |C| \le |\mathrm{supp}(E_1)\cap C| + |\mathrm{supp}(E_2)\cap C| \le 2 \alpha_{\mathrm{out}}|C| +2b,
      \end{equation}
      which contradicts \eqref{eq:2b-ell-inequality}.
  \end{proof}

  \begin{prop} \label{prop:low-dense-relation-well}
      Let $\tau = \sigma(Q)$ and $\tau^\prime = \sigma(Q^\prime)$ be good syndromes (Definition \ref{def:good-syndrome}).  If $Q\propto RQ^\prime$ (up to phase) and $R$ is reduced and  $\ell$-easily correctable, then for any connected $C\subset |\mathcal{V}|$ with $|C| \ge \ell$, \begin{equation}
          |\mathrm{supp}(R) \cap C| \le \frac{2\zeta}{\eta}|C|. \label{eq:2zetaetaC}
      \end{equation}  
  \end{prop}
  \begin{proof}
       Since $\sigma(Q) = \sigma(R)\triangle \sigma(Q^\prime)$ we know that \begin{equation}
          |\sigma(R) \cap \partial C| \le |\sigma(Q) \cap \partial C| + |\sigma(Q^\prime) \cap \partial C| \le 2\zeta |C|. \label{eq:2zetaC}
      \end{equation}
      Now apply Proposition \ref{prop:confinement_dense}, and observe a contradiction between \eqref{eq:2zetaC} and \eqref{eq:etaalphaC} unless \eqref{eq:2zetaetaC} is obeyed.
  \end{proof}

  \begin{cor}[Equivalence relation on wells] \label{cor:well-equivalence}
       Let $\sigma_{1,2,3} = \sigma(Q_{1,2,3})$ be good syndromes. If \eqref{eq:2b-ell-inequality} holds,  there is an equivalence relation $\sim_J$ on good syndromes, with $\sigma_1 \sim_J\sigma_2 $ if $Q_1Q_2$ is $\ell$-easily correctable, obeying transitivity:  $\sigma_1\sim_J \sigma_2$ and $\sigma_2\sim_J \sigma_3$ implies $\sigma_1 \sim_J\sigma_3$, if \begin{equation}
          \zeta < \frac{\eta}{4}. \label{eq:zetaeta4}
      \end{equation}
  \end{cor}
  \begin{proof}
        By assumption,  $Q_2 \propto R_{21}Q_1$ and $Q_2 \propto R_{23}Q_3$ with $R_{21}$ and $R_{23}$ both $\ell$-easily correctable.   Therefore, $Q_1 \propto R_{13}Q_3$ with $R_{13} \propto R_{21}R_{23}$.  For any connected $C\subset\mathcal{V}$ with $|C| \ge \ell$, we use Proposition \ref{prop:low-dense-relation-well} to find \begin{equation}
          |\mathrm{supp}(R_{13})\cap C| \le |\mathrm{supp}(R_{21})\cap C| + |\mathrm{supp}(R_{23})\cap C| < \frac{4\zeta}{\eta}|C|.
      \end{equation}
      \eqref{eq:zetaeta4} shows that $|\mathrm{supp}(R_{13}) \cap C| < |C|$ for any connected $|C|\ge \ell$, which means that $R_{13}$ is $\ell$-easily correctable, guaranteeing the transitivity relation.
  \end{proof}

  Corollary \ref{cor:well-equivalence} does not necessarily guarantee the existence of multiple wells (up to logical sectors!), but it does imply that any good syndromes contained within a single well are related by an easily correctable error.  For simplicity in what follows, we will select rather arbitrary choices of reference syndrome for each well, and refer (when needed) to distinct wells by indices $J,J^\prime$ etc.  The choice of boundaries of a well may depend on the choice of reference syndrome chosen.   If multiple wells do exist, we can establish that they must be far apart in distance (related by large connected error clusters):
  
  \begin{cor}[Separation between wells]
  Given \eqref{eq:zetaeta4}, the smallest Hamming distance between two distinct wells $J\ne J^\prime$ is \begin{equation}
       \min_{Q_1 \in J, Q_2\in J^\prime } |Q_1Q_2|_{\mathrm{red}}  \ge (1-2\alpha_{\mathrm{max}})\ell.\label{eq:well_distance}
     \end{equation}
 \end{cor}
 \begin{proof}
    Let $R_1$ and $R_2$ be the well centers of $J$ and $J^\prime$ respectively.  Let $D$ be the reduced weight Pauli that takes us between the closest two points in the outer bottleneck set of these two wells, which we take to be associated with errors $E_1R_1$ and $E_2R_2$ respectively.   Hence $E_1R_1E_2R_2 D = S\in\mathcal{S}$ is a pure stabilizer.  Since we do \emph{not} need $R_{1,2}$ to be reduced weight, define $\widetilde{R}_2 := R_2 S$ and treat this as the new well center.

    Corollary \ref{cor:well-equivalence} then shows that since $J\ne J^\prime$, any error $F := R_1 \widetilde{R}_2$ is not $\ell$-easily correctable: there exists connected $C\subset \mathrm{supp}(F)$ obey $|C| \ge \ell$.  Now consider restricting the support of $D$, $E_1$ and $E_2$ to $C$.  We know that \begin{equation}
         |D_C| \ge  |C| - |(E_1)_C|- |(E_2)_C| \ge (1-2\alpha_{\mathrm{max}})|C|
    \end{equation}
    using the definition of the outer bottleneck in Definition \ref{def:bottleneck_set}.  Since $|C|\ge \ell$ we obtain \eqref{eq:well_distance}.
 \end{proof}

  \begin{thm}[No logical errors in a well] \label{thm:no-logical-error}
    For every dressed logical $\overline{L}$ from Definition \ref{def:dressed_logical}, if \begin{equation}
          q < (1-2\alpha_{\mathrm{max}})\ell ,  \label{eq:ell-condition-final}
     \end{equation} 
     then for every well and every Pauli string $A$ with $|A| \le q$,  \begin{equation}  \label{eq:PAPoutL0}
     [P_{\mathrm{out}}AP_{\mathrm{out}} ,\overline{L}]  =  0.
     \end{equation}
     Equivalently, for some operator $\widetilde{A}$. \begin{equation}
         W^\dagger (P_{\mathrm{out}}AP_{\mathrm{out}}) W = I \otimes \widetilde{A}. \label{eq:WPoutA}
     \end{equation}
 \end{thm}
 \begin{proof}
     Consider the encoding isometry in Definition \ref{def:isometry}, and two errors $Q_\sigma , Q_\tau  \in \mathcal{X}_{\mathrm{out}}$.  Let $Q_J$ be the error that pushes us from a codeword to the center of the well of interest. Define the restricted isometry $w_\sigma$ by  \begin{equation}
         w_\sigma |\phi\rangle  := Q_\sigma Q_J \mathcal{E}|\phi\rangle 
     \end{equation}   
     with $w_\tau$ defined analogously.   Now let us evaluate the matrix element $\langle \phi^\prime|w_\tau^\dagger A w_\sigma |\phi\rangle  $.  If $A Q_\sigma Q_\tau \notin C(\mathcal{S})$ [namely this operator has a non-trivial syndrome], then the matrix element is zero by construction, so assume that $\sigma(AQ_\sigma Q_\tau)=\emptyset$.  We now wish to show that this operator is a pure stabilizer.  Suppose that it was not: then by Proposition \ref{prop:cluster_correction}, there must be a connected set of vertices $C$, with $|C| \ge \ell$, with $C \subseteq \mathrm{supp}(AQ_\sigma Q_\tau)$.
This is a contradiction:  Definition \ref{def:bottleneck_set} also implies that   \begin{equation}
         |C| \le |\mathrm{supp}(Q_\sigma )\cap C| + |\mathrm{supp}(Q_\tau )\cap C| + |\mathrm{supp}(A)\cap C| \le 2\alpha_{\mathrm{out}}|C|+2b+q. \label{eq:suppQsigmaC}
     \end{equation}
     If \eqref{eq:ell-condition-final} holds, \eqref{eq:suppQsigmaC} is inconsistent with any $|C|\ge \ell$.  Therefore we conclude $AQ_\sigma Q_\tau \in \mathcal{S}$.  \eqref{eq:WPoutA} follows from \eqref{eq:PAPoutL0} and Corollary \ref{cor:W-on-L}.
 \end{proof}

 \section{Main result}
 In this section, we describe the problem we will study in this paper and state the main result, whose proof will then take up the next two sections.
 \begin{defn}[Perturbed Hamiltonian]\label{def:perturbed_H}
     Let $H_0$ be the ``fixed point" Hamiltonian of a $(\Delta_{\mathrm{B}},\Delta_{\mathrm{C}})$ Pauli stabilizer LDPC code with linear confinement.\footnote{For brevity we do not restate all the properties from Section \ref{sec:code}; import them all here.}  We now consider the perturbed Hamiltonian \begin{equation}
         H = H_0 + \epsilon V,
     \end{equation}
     where $V$ is $q$-local and \textbf{extensive},\footnote{The bookkeeping factor $\epsilon$ should be used to record the actual smallness of the perturbation!} which is defined for our purposes as follows:  there exists a decomposition \begin{equation}
         V = \sum_{X\subset\mathcal{V} : |X|\le q } V_X
     \end{equation}such that each $V_X$ acts non-trivially only on sites in $X$, and   \begin{equation}
         \max_{x\in\mathcal{V}} \sum_{X\ni x}\lVert V_X\rVert \le 1. \label{eq:extensive}
     \end{equation}
     We also assume that $\mathrm{tr}(V)=0$.
 \end{defn}
 \begin{prop}\label{prop:extensive}
     For any Pauli string $R$, \begin{equation}
         \lVert [V,R]\rVert \le 2|R|.  \label{eq:extensive_R}
     \end{equation}
 \end{prop}
 \begin{proof}
     This follows directly from \begin{equation}
         \lVert [V, A_x]\rVert = \left\lVert \sum_{X\ni x} [V_X,A_x] \right\rVert \le 2  \sum_{X\in x} \left\lVert V_x \right\rVert  \le 2
     \end{equation}
     and the identity $[V,A_xA_y] = [V,A_x]A_y + A_x[V,A_y]$ applied repeatedly to a Pauli string of length $R$, along with another triangle inequality.
 \end{proof}

The intuition is that Proposition \ref{prop:extensive}, combined with linear confinement (Definition \ref{def:confinement}), means that low-energy states will mostly look like small error clusters on top of codewords (or the local minima in other wells).  Moreover, because the dressed logical algebra can fix correctable errors, we might expect that the dressed logical algebra should be an \emph{emergent} symmetry of these low-energy states.   The following theorem, our main result, makes these ideas precise.

 \begin{thm}[Robust emergent symmetry]\label{thm:main}
Given $H$ from Definition \ref{def:perturbed_H} and a code with a confinement barrier $\ell > c_1\log n$ for a sufficiently large O(1) constant $c_1$, there exist positive O(1) constants $\epsilon$, $\mu$, $\zeta$ and $c_2$ such that the following statements hold.

Pick any well $J$ centered at a $\zeta$-good syndrome, and define the Hamiltonian \begin{equation}
    \widehat{H} := P_{\mathrm{out}}HP_{\mathrm{out}},
\end{equation}
Let $|E\rangle$ denote the non-trivial eigenstates [$\widehat{H}|E\rangle = E|E\rangle$ -- the notation is a little lazy regarding degeneracies!] of $P_{\mathrm{out}}HP_{\mathrm{out}}$ obeying $P_{\mathrm{out}}|E\rangle = |E\rangle$.   Let \begin{equation}
    \Omega(E) := \mathrm{tr}\left(P_{\mathrm{out}} \mathrm{\Theta}\left(E-\widehat{H} \right) \right)
\end{equation}denote the number of eigenvalues of $\widehat{H}$ below $E$.  If $E<\mu n$,  $\alpha_{\mathrm{max}}<\frac{1}{2}$ and \begin{equation}
    q < \min((1-2\alpha_{\mathrm{max}})\ell, (\alpha_{\mathrm{max}}-\alpha_{\mathrm{in}})\ell), 
\end{equation}then there is a subspace of low-energy eigenstates of $\widehat{H}$ in $P_{\mathrm{out}}$,  in the image of orthogonal projector $P_{\mathrm{good}} \le P_{\mathrm{out}}\mathrm{\Theta}(E-\widehat{H})$, with \begin{equation}
    \mathrm{tr} (P_{\mathrm{good}}) \ge \left(1 - \mathrm{e}^{-c_2 \ell /2} \right)\Omega(E), \label{eq:trPgood}
\end{equation}
such that in every initial state $\rho = P_{\mathrm{good}}\rho P_{\mathrm{good}}$, an arbitrary dressed logical $\overline{L}$ (Definition \ref{def:dressed_logical}) is an approximate symmetry algebra: for all times \begin{equation}
    |t| < t_* := (\epsilon  n)^{-1} \mathrm{e}^{c_2\ell /8}, \label{eq:long-time-bound}
\end{equation} 
every dressed logical operator is approximately a symmetry of the dynamics in the state $\rho$:
\begin{equation}\label{eq:logical-lives}
   \mathrm{Re}\left(\mathrm{tr}\left(\rho \overline{L}(t)^\dagger \overline{L} \right)\right) \ge 1 - 2 \mathrm{e}^{-c_2\ell/4} .
\end{equation}
 \end{thm}
 \begin{proof}
     Provided in Section \ref{sec:thmproof}.
 \end{proof}

 A technical remark about the applicability of Theorem \ref{thm:main} is that the existence of a robust emergent symmetry does \emph{not} depend on the same structural properties that are necessary to prove the absolute stability of codes as gapped quantum phases \cite{YinLucas2025StableLDPC,DeRoeckEtAl2025LDPCStability}.   In these papers, ``check soundness" or ``local topological order" are required.   This is not equivalent to linear confinement -- one can have either check soundness without linear confinement (as in the 2d toric code) or linear confinement without check soundness in pathological models such as \begin{equation}
     H_0 = -S_1 - \sum_{v\in \mathcal{V}}\sum_{S_j, S_{j^\prime} : \mathrm{supp}(S_j) \cap \mathrm{supp}(S_{j^\prime}) \ni v} S_jS_{j^\prime} \label{eq:check-soundness}
 \end{equation} 
 with a suitable expander code with high unique-neighbor expansion.  It is natural that linear confinement, rather than check soundness, is the important property needed for emergent symmetries.  Linear confinement should be expected to provide (free) energy barriers to nucleating logical errors, which we will make precise when proving Theorem \ref{thm:main}.  In contrast, check soundness forbids pathological models such as \eqref{eq:check-soundness}, where the ground states are not stable to perturbations of the form $+\epsilon \sum S_j$.  Basically, check soundness forbids ``classical" stabilizer-like perturbations from switching between two orthogonal codespaces under a small perturbation;  linear confinement ensures the robustness of perturbed codestates to uncorrectable errors under the dynamics.

 A second technical remark is that linear confinement is likely too strong of a requirement for such an emergent symmetry; we do expect an analogous result to Theorem \ref{thm:main} for the four-dimensional toric code, which cannot have linear confinement (Proposition \ref{prop:expander-needed}).  The proof of this result will be more non-trivial however, because the ``repair catalog" used in the proof of Theorem \ref{thm:qpc} (establishing a Peierls condition) critically relies on linear confinement, in the present paper.

A final, more physical, remark about Theorem \ref{thm:main} is that  the constants $\mu$ and $\zeta$ do not depend on $\epsilon$.  This is useful for the following reason:  many of the expander LDPC codes of interest in this paper have exponentially many low-energy wells \cite{Hong:2024vlr,PlackeEtAl2024TopologicalSpinGlass}, many of which have a finite violated-check density $\zeta$ relative to the wells around codewords.  Our theorem is interesting when applied to any such well where we are guaranteed an extensive (exponential in $n$) number of eigenstates to which we can apply Theorem \ref{thm:main}. 

\begin{cor}\label{cor:extensive}
    So long as $E<\mu n / 2$, and $\zeta$ is sufficiently small, for sufficiently small $\epsilon$, there are an extensive [$\exp(\mathrm{\Theta}(n))$] number of orthogonal states with a robust emergent symmetry in every well around a $\zeta$-good syndrome. 
\end{cor}
\begin{proof}
    Provided in Section \ref{sec:cor-proof}.
\end{proof}

 \section{Microcanonical quantum Peierls condition}
 %In this section, we prove that the projections $P_a$ defined in Definition \ref{} are surrounded by bottleneck sets, and that these bottleneck sets obey a microcanonical version of the quantum Peierls condition for a generic $H$ from Definition \ref{def:perturbed_H}.

 \subsection{Summary of the idea}

 As we will see, Theorem \ref{thm:main} comes from the fact that the dynamics of typical low-energy states in a well get trapped in the inner bottleneck $P_{\mathrm{in}}$ for a long time.  The easiest way to show that, which we will do in Theorem \ref{thm:unitary},  is to show that most low energy states are in $P_{\mathrm{in}}$. More formally, we wish to prove: 
\begin{thm}[Microcanonical quantum Peierls condition] \label{thm:qpc}
 Define the mixed state \begin{equation}\label{eq:def_rho_def_pi}
    \rho(E) := \frac{1}{\Omega(E)}\Pi(E) := \frac{1}{\Omega(E)}  \sum_{E^\prime \le E} |E^\prime\rangle \langle E^\prime |  
\end{equation}
where $\Omega(E)$ is the number of eigenvalues $\le E$ of $\widehat{H}$ on $P_{\mathrm{out}}\mathcal{H}$.  For sufficiently large $n$, there exists a O(1) constant $0<c_1<\infty$ such that if \begin{equation}
    \ell > c_1 \log n ,
\end{equation} $E < \mu n$ with\footnote{It seems likely that the second term in both our expressions for $\mu$ and $\epsilon$ will always be the important limitation in practice, as $\chi$ is most naturally the large parameter in a typical code.} \begin{equation}
    \mu :=  \min \left(\frac{1+\log (4z)+2c_1 }{24\chi} , \frac{c_{\mathcal{U}}\mathrm{e}^{-12 \chi \Delta_{\mathrm{B}}}}{6 + 24 \chi qz }  \right), \label{eq:def_mu}
\end{equation}where $c_{\mathcal{U}}$ is a constant that depends on $\alpha_{\mathrm{in}}$ and $\alpha_{\mathrm{max}}$ given in \eqref{eq:def_cU}, and  $\chi  = c_5/\eta $, with $\eta$ given in Definition \ref{def:confinement} (a long formula for  $c_5$ is given in \eqref{eq:chi-finally}), 
\begin{equation}\label{eq:epsilon-bound}
    \epsilon < \min\left( \frac{\Delta_{\mathrm{B}}}{3(z+1)}, \frac{2(1+\log (4z) + 2c_1) }{6\chi  +3 \chi^3(\Delta_{\mathrm{B}}q)^2 (1+z)4^q \mathrm{e}^{4\chi \Delta_{\mathrm{B}}q}} , \frac{\mu}{4}\right) , 
\end{equation}
and \begin{equation}
    \zeta < \frac{3\log 2 + (1+3\alpha_{\mathrm{max}})(1+\log(4z)+2c_1)}{2\chi}, \label{eq:bound-zeta}
\end{equation}
then there exists O(1) constant $0<c_2<\infty$ such that \begin{equation}
    \mathrm{tr}\left( \rho (P_{\mathrm{out}} - P_{\mathrm{in}}) \right) =: \mathcal{F} < \mathrm{e}^{-c_2 \ell }. \label{eq:def_mathcalF}
\end{equation}
\end{thm}
The proof of this theorem is quite involved and its proof, together with a number of technical developments needed to prove it, will form the rest of this section.  In a nutshell, the strategy is to first show that there exists an energy-lowering quantum channel that removes large clusters, and secondly that we can add this energy back to the system without creating large clusters, while discovering vastly more orthogonal states in the Hilbert space.   Moreover, by comparing how much we ordinarily repair using this channel, we will show that this channel rarely needs to remove a large cluster.

 \subsection{The repair catalog}
\begin{defn}[Repair catalog]\label{def:repair}
    The repair catalog consists of pairs $\lambda := (A,R)$ where either $A=\emptyset$ and $R=I$, or $A \subset\mathcal{V}$ has the property that $A=A_1\sqcup \cdots \sqcup A_m$ with every $|A_i| \ge \ell$ a connected set, and $R$ is a Pauli string supported on the qubits in $A$; we allow all $4^{|A|}$ such strings as valid $R$.   Define the parameters \begin{equation}
         p_\tau(\lambda) := \frac{\mathrm{e}^{\chi u_\tau(R) - \theta |A| - \nu |R|}}{Z_\tau }, \label{eq:p_sigma-def}
    \end{equation}
    with \begin{equation}
        u_\tau(R) := |\tau| - |\tau \triangle \sigma(R)| \label{eq:def_u_tau}
    \end{equation} and \begin{equation}
        Z_\tau = \sum_{\lambda=(A,R)} \mathrm{e}^{\chi u_\tau(\sigma)- \theta |A| - \nu |R|}.
    \end{equation}
    Note that \begin{equation}
        Z_\tau \ge 1  \label{eq:Zsigmage1}
    \end{equation} because of the do-nothing repair included in each sum. 
\end{defn}
\begin{prop}\label{prop:counting-clusters-p}
    The number $\mathcal{N}_s$ of $\lambda=(A,R)$ in the repair catalog with $|A|=s$ obeys \begin{equation}
        \mathcal{N}_s \le \mathrm{e}^{ys} \label{eq:counting_A}
    \end{equation}
    where \begin{equation}
       y = 1 + \log (4z) + \frac{2}{\ell }\log (2n).
    \end{equation}
\end{prop}
\begin{proof}
      There are at most $m = \lfloor s/\ell \rfloor $ disconnected components in $A$ by its construction.   Pick a root for each disconnected component of $A$ of size $s_i$, around which we will count the number of connected clusters: there are at most $n^m$ such choices.  Following \cite{Hong:2024vlr}, we see that on a graph of maximum degree $z$ (Proposition \ref{prop:max-degree}), the number of clusters of size $s_i$ rooted at some specific vertex is bounded by $(\mathrm{e}z)^{s_i}$; the factor $\mathrm{e}$ counts different shapes of clusters.     Our total bound on the number of choices of clusters of sizes $s_1,\ldots, s_m$ is \begin{equation}
          \mathcal{N}_A \le \prod_{i=1}^m n (\mathrm{e}z)^{s_i} \le (\mathrm{e}zn^{1/\ell})^s
      \end{equation}
      since $s_1+\cdots + s_m = \ell$.  Once we choose each $A_i$, we get to choose one of the $4^{|A|}$ choices of $R$.  Lastly we need to count the number of possible $(s_1,\ldots, s_m)$, which is bounded by \begin{equation}
          \left(\begin{array}{c} s+m-1 \\ m-1 \end{array}\right) < (2s)^m\le (2n)^m 
      \end{equation}as $n>s$.  Combining everything with a little loosening of constants for convenience leads to \eqref{eq:counting_A}.
\end{proof}
\begin{cor}\label{cor:exp-bound}
    If $\theta>y$, then \begin{equation}
        \sum_{\lambda = (A,R) : |A| > s_*} p_\tau(\lambda) < \frac{\mathrm{e}^{\chi |\tau| - (\theta-y) s_*}}{1-\mathrm{e}^{-(\theta-y)}}.
    \end{equation}
\end{cor}
\begin{proof}
    Follows immediately from Proposition \ref{prop:counting-clusters-p}, \eqref{eq:p_sigma-def} and \eqref{eq:Zsigmage1}.
\end{proof}

\begin{defn}[Repair channel]
Define the repair channel \begin{equation} \label{eq:def_Rlambda}
    \mathcal{R}(\rho) := \sum_\lambda \mathcal{R}_\lambda (\rho) := \sum_{\lambda=(A,R)} R F_\lambda \rho F_\lambda R
\end{equation}
where \begin{equation}
    F_\lambda := \sum_\tau\sqrt{p_\tau(\lambda)}P_\tau.
\end{equation}
Importantly here, $P_\tau$ includes all possible syndromes $\tau$. 
\end{defn}  
\noindent Notice that \begin{equation}
    \sum_\lambda F_\lambda^2 = \sum_\lambda\sum_{\tau,\tau^\prime}\sqrt{p_\tau(\lambda)}P_\tau \sqrt{p_{\tau^\prime}(\lambda)}P_{\tau^\prime} = \sum_\tau\sum_\lambda p_\tau(\lambda) P_\tau   = I \label{eq:Flambda2}
\end{equation}
This verifies that $\mathcal{R}$ is a quantum channel.
\begin{lem}\label{lem:repair-2-cases}
    Choose constants $\chi$, $\theta$ and $\nu$ such that \begin{equation} \label{eq:lemma_def_c}
        c := \min (\nu(1-2\alpha_{\mathrm{max}}) - \theta \alpha_{\mathrm{max}} ,\chi\eta \alpha_{\mathrm{in}}- \theta - \nu ) - 2\chi\zeta - y - 3\log 2  > 0 .
    \end{equation}
    Then \begin{equation}
        P_{\mathrm{out}}\mathcal{R}^\dagger (I-P_{\mathrm{in}})P_{\mathrm{out}} \le \delta_{\mathrm{r}}P_{\mathrm{out}} \label{eq:Pout-repair}
    \end{equation}
    where \begin{equation}
        \delta_{\mathrm{r}} = \frac{2n \mathrm{e}^{-c\ell}}{1-\mathrm{e}^{-c}}. \label{eq:delta_r_ineq}
    \end{equation}
\end{lem}
\begin{proof}
We begin by manipulating the expression on the left hand side of \eqref{eq:Pout-repair} to get more intuition for what it is:  \begin{align} \label{eq:Pout-repair-2}
    P_{\mathrm{out}}\mathcal{R}^\dagger(I-P_{\mathrm{in}}) P_{\mathrm{out}} &= \sum_{\lambda=(A,R)} P_{\mathrm{out}} F_\lambda R(I-P_{\mathrm{in}})RF_\lambda P_{\mathrm{out}} \notag \\
    &= \sum_{\lambda=(A,R)} \sum_{\tau \in \mathcal{B}_{\mathrm{out}} \; : \; \tau \triangle \sigma(R) \notin \mathcal{B}_{\mathrm{in}}}p_\tau(\lambda) P_\tau.
\end{align}
It may be more intuitive to think about this object as being traced over by a density matrix, in which case, it counts the probability that we started inside of the outer bottleneck of some well $J$, and the repair did not push us into the inner bottleneck.   There are two ways this could happen: (\emph{1}) we start in $\mathcal{B}_{\mathrm{in}}$ and accidentally nucleate a large cluster, pushing us to the outer bottleneck; (\emph{2}) we start in $\mathcal{B}_{\mathrm{out}}\setminus \mathcal{B}_{\mathrm{in}}$ and fail to repair a $>\alpha_{\mathrm{in}}$-dense cluster of size $\ge \ell$.  

However, it will be a bit easier to instead organize the proof as follows.  Let $Q$ be an error associated with the reference syndrome $\tau_J$ for the well $J$;  let $E\in \mathcal{B}_{\mathrm{out}}$ then be applied to $Q$, such that $\tau = \sigma(EQ)$.  Let $F:=RE$ where $R$ is the candidate repair in \eqref{eq:Pout-repair-2}.   We want to track separately the possibility that (\emph{1}) $F$ contains a connected component with size $\ge \ell$, such that linear confinement might fail;  (\emph{2}) $F$ has all connected components with size $<\ell$, such that we may apply linear confinement, but is still bad.

\textbf{Case 1: creating a large connected error.}  By assumption, $Q$ has a $\zeta$-good syndrome and $E \in \mathcal{B}_{\mathrm{out}}$.  So if $C\subset \mathrm{supp}(F)$ is a maximal connected component with $|C| =s \ge \ell$ -- meaning that $\sigma(F) = \sigma(F_C)\sqcup\sigma(F_{C^{\mathrm{c}}})$ -- then we can compare the unwanted repair with $\lambda=(A,R)$ to the alternative repair $\lambda^\prime = (A\cup C, F_C^\dagger R)$.   Notice that since $Q$ is $\zeta$-good, and the repair $R^\prime$ can only undo the checks that were flipped by $R$ (in the codeword well) we cannot increase the syndrome too much by choosing $\lambda^\prime$: \begin{align} \label{eq:sigmaRprimeEQ}
         |\sigma(R^\prime EQ)| -|\sigma(R EQ)|  &\le \left[|\sigma((R^\prime E)_C)| + |\sigma (Q)\cap {\partial C}| \right] - \left[|\sigma((RE)_C)| - |\sigma (Q)\cap {\partial C}| \right]  \notag \\
         &\le  2\zeta |C| 
    \end{align} 
    since $|\sigma((R^\prime E)_C)|=0$ by construction.
 The set $A^\prime = A \cup (\mathrm{supp}(E)\cap C)$, since every site in $C\setminus \mathrm{supp}(E)$ is a site where $R$ must have a non-trivial Pauli, and hence lies in $A$, meaning that \begin{equation} \label{eq:AAprimebig}
     |A^\prime| \le |A| + |\mathrm{supp}(E)\cap C| \le |A| + \alpha_{\mathrm{max}} s.
 \end{equation}Finally, \begin{equation}
        |R|-|R^\prime| \ge  \left[ |(RE)_C| - |E_C|\right] - \left[ |(R^\prime E)_C| + |E_C|\right]  \ge (1-2\alpha_{\mathrm{max}})s. \label{eq:RminusRprime}
    \end{equation}
Combining \eqref{eq:sigmaRprimeEQ}, \eqref{eq:AAprimebig} and \eqref{eq:RminusRprime}, we find  \begin{equation}
    \frac{p_\tau(\lambda)}{p_\tau(\lambda^\prime)} \le \mathrm{e}^{-(\nu(1-2\alpha_{\mathrm{max}}) - \theta \alpha_{\mathrm{max}} -2\chi \zeta)s}. \label{eq:ratio-p-tau}
\end{equation}

\textbf{Case 2: maintaining a bad syndrome with small connected components.} Now suppose that even though $F$ has no large connected components, there remains a maximal connected set $C$ with $|C|=s\ge \ell$ and  $|F_C| > \alpha_{\mathrm{in}}s$. Proposition \ref{prop:confinement_dense} implies that there exists a Pauli string repair $RR^\prime$ with $\mathrm{supp}(RR^\prime)\subseteq C$ such that \begin{equation}
        |\sigma(R^\prime EQ)| - |\sigma(REQ)| \le 2\zeta |C| - \eta |F_C| \le (2\zeta - \eta \alpha_{\mathrm{in}})s.
    \end{equation}
This time we use the simpler bounds $|A^\prime| \le |A| +s$ and $|R^\prime| \le |R|+s$. Analogous to \eqref{eq:ratio-p-tau}, \begin{equation}
        \frac{p_\tau(\lambda)}{p_\tau(\lambda^\prime)} \le \mathrm{e}^{- [ \chi(\eta \alpha_{\mathrm{in}}-2\zeta)- \theta - \nu ]s}.\label{eq:ratio-p-tau2}
    \end{equation}

Now we combine \eqref{eq:ratio-p-tau} and \eqref{eq:ratio-p-tau2} to control the total failure probability.  Consider fixing a good repair $\lambda^\prime$ for which $\tau \triangle \sigma(R^\prime)\in \mathcal{B}_{\mathrm{in}} \triangle \tau_J$.  To pick candidate bad choices of $\lambda=(A,R)$, we have to choose the connected set $C$ with $|C|\ge \ell$; Proposition \ref{prop:counting-clusters-p} controls the number of such sets, up to a factor of $n$ (the choice of root qubit for the set $C$).  Given $C$, there are at most $2^s$ choices of $A \cap C$ and $4^s$ choices of Pauli repair $R_C$ restricted to the bad-repair region $C$ (ignoring that $R$ must only act in $A$, leading to an overcount).  Therefore, \begin{align}
    \sum_{\lambda = (A,R) \; : \; \tau \triangle \sigma(R)\notin \mathcal{B}_{\mathrm{in}}} p_\tau(\lambda)&\le 2\times n\sum_{s=\ell}^n \mathrm{e}^{-(c+y+3\log 2)s}\mathcal{N}_s \cdot 2^s \cdot 4^s \times \sum_{\lambda^\prime = (A^\prime,R^\prime)} p_\tau(\lambda^\prime) \notag \\
    &\le 2n\sum_{s=\ell}^n \mathrm{e}^{-c\ell} \cdot 1 . \label{eq:bounding-repairs}
\end{align}     
The overall prefactor of 2 counts the two failure mechanisms we described in the 2 cases. Performing the geometric sum, using the definition of $\delta_{\mathrm{r}}$ in \eqref{eq:delta_r_ineq},  we find \eqref{eq:Pout-repair} by combining \eqref{eq:Pout-repair-2} with \eqref{eq:bounding-repairs}.
\end{proof}

Lemma \ref{lem:repair-2-cases} does \emph{not} show that only a single repair map $\lambda$ dominates.  There may be may very similar repair maps all of which have not-so-different $p_\tau(\lambda)$.  The key point is that any two $p_\tau(\lambda)$s that are comparably important must not differ by a large dense cluster of errors.   We can make this a little more quantitative.   Define the following operators, diagonal in syndrome space: \begin{subequations}\begin{align}
   \overline{R} &:= \sum_\tau  \overline{R}_\tau P_\tau  := \sum_\tau \left[\sum_\lambda p_\tau(\lambda)|R|\right] P_\tau , \label{eq:def_overlineR} \\
    \overline{A} &:= \sum_{\tau} \overline{A}_\tau P_\tau := \left[\sum_{\lambda=(A,R)} p_\tau(\lambda)|A| \right] P_\tau.
\end{align}
\end{subequations}
   Notice the simple inequality \begin{equation}
        \overline{A} \ge \overline{R}, \label{eq:AR-inequality}
    \end{equation}
    which follows from the fact that $\mathrm{supp}(R) \subseteq A$ for every element of the repair catalog.   The following corollary will also prove useful later: 
    \begin{cor}\label{cor:min-repair-size}
        The following equality holds: \begin{equation}
            P_{\mathrm{out}} \overline{A} P_{\mathrm{out}} \ge \ell (1-\delta_{\mathrm{r}})(P_{\mathrm{out}}-P_{\mathrm{in}}). \label{eq:mostlymodify}
        \end{equation}
    \end{cor}
    \begin{proof}
    \eqref{eq:mostlymodify} involves operators that can be simultaneously diagonalized; the projectors $P_\tau$ that obey $P_\tau = P_\tau (P_{\mathrm{out}} - P_{\mathrm{in}})$ are syndromes that lie in the outer, but not inner, bottleneck.   
        By construction of the repair catalog, if $\lambda =(A,R) \ne \emptyset$, then $|A| \ge \ell$.   Now take \eqref{eq:Pout-repair}, multiply on both sides (on the right, e.g.) by $P_\tau$ (with $\tau$ an outer but not inner syndrome), and evaluate the trace.  The result is that \begin{equation}
            p_\tau(\emptyset)\mathrm{tr}(P_\tau) \le \delta_{\mathrm{r}}\mathrm{tr}(P_\tau),
        \end{equation}
        namely $p_\tau(\emptyset) \le \delta_{\mathrm{r}}$.  As such for every such $\tau$, $\overline{A}_\tau \ge \ell (1-p_\tau(\emptyset)) \ge \ell (1-\delta_{\mathrm{r}})$.  This verifies \eqref{eq:mostlymodify}.  
    \end{proof}

 \subsection{Constructing many states in the bottleneck}
Having defined a repair channel $\mathcal{R}$ that (mostly) pushes states from $P_{\mathrm{out}}$ to $P_{\mathrm{in}}$, we now construct a ``re-insertion" channel $\mathcal{A}$ which can add a finite energy density to the repaired states in $P_{\mathrm{in}}$ without leaving $P_{\mathrm{out}}$.  This will prove very useful in demonstrating that the vast majority of states in $P_{\mathrm{out}}$ -- at sufficiently low energy -- are also in $P_{\mathrm{in}}$.

\begin{defn}[Re-insertion set]\label{def:reinsertion}
    Choose an odd integer $r \ge 3$ with $\ell > r$ such that \begin{equation} \label{eq:r-requirement}
        \frac{2}{r+1} < \alpha_{\mathrm{out}} - \alpha_{\mathrm{in}}.
    \end{equation}
    Then define a \textbf{re-insertion set} of vertices $\mathcal{U} \subset \mathcal{V}$ with \begin{equation} \label{eq:def_cU}
        |\mathcal{U}| = \left\lfloor \left(1 + z \frac{(z-1)^r - 1}{z-2}\right)^{-1} n\right\rfloor  =: c_{\mathcal{U}}n
    \end{equation}
    where $z$ was defined in Proposition \ref{prop:max-degree}, with the property that for any two distinct elements $u\ne v\in \mathcal{U}$, $\mathrm{dist}(u,v) \ge r$.  
\end{defn}
\begin{prop}
    A re-insertion set $\mathcal{U}$ always exists.
\end{prop}
\begin{proof}
    Let $\mathsf{B}_r(v)\subset\mathcal{V}$ denote the subset of vertices within distance $\le r$ of $v$.  Since $\mathcal{V}$ has maximum degree $z > 2$ (Proposition \ref{prop:max-degree}),\footnote{The size of this ball is saturated if and only if $\mathsf{B}_r(v)$ looks like a $z$-regular tree, rooted at $v$, of depth $r$.  If the graph had any loops, then the size of $\mathsf{B}_r(v)$ would be reduced.} \begin{equation}
        |\mathsf{B}_r(v)| \le 1+z\sum_{j=0}^{r-1}(z-1)^j = 1+z \frac{(z-1)^r - 1}{z-2} .
    \end{equation}
    We may construct $\mathcal{U}$ recursively:  pick an arbitrary vertex $v_1\in \mathcal{V}$ and set $\mathcal{U}_1 = \lbrace v_1\rbrace $.  Construct $\mathcal{U}_2$ by picking $v_2 \in \mathcal{V}\setminus \mathsf{B}_r(v_1)$ and setting $\mathcal{U}_2 = \mathcal{U}_1 \sqcup \lbrace v_2\rbrace$.  Iterate this process, taking $v_m \in \mathcal{V}\setminus (\mathsf{B}_r(v_1)\cup \cdots \cup \mathsf{B}_r(v_{m-1}))$ and $\mathcal{U}_m = \mathcal{U}_{m-1}\sqcup \lbrace v_m\rbrace$.  By construction, $\mathrm{dist}(v_i,v_j) > r$ for any $i\ne j$.  Until $m\ge c_{\mathcal{U}}n$, there always exists another vertex we can add to the set, by the pigeon-hole principle, guaranteeing the existence of a re-insertion set $\mathcal{U}$.
\end{proof}
\begin{prop}
    Let $E\in \mathcal{X}_{\mathrm{in}}$ be any Pauli error supported in the inner bottleneck set, and $E^\prime$ be any error with $\mathrm{supp}(E^\prime) \subset \mathcal{U}$, for any re-insertion set $\mathcal{U}$.   Then $EE^\prime \in \mathcal{X}_{\mathrm{out}}$. \label{prop:stay-in}
\end{prop}
\begin{proof}
From Definition \ref{def:bottleneck_set}, we know that for any connected subset $C\subset \mathcal{V}$ with $|C|\ge \ell$, \begin{equation}
    |\mathrm{supp}(EE^\prime)\cap C| \le |\mathrm{supp}(E)\cap C| + |\mathrm{supp}(E^\prime )\cap C| \le \alpha_{\mathrm{in}}|C| + |\mathrm{supp}(E^\prime )\cap C|. \label{eq:Uexist-1}
\end{equation}
We now claim that \begin{equation}
    |\mathrm{supp}(E^\prime )\cap C| \le \frac{2}{r+1}|C|,\label{eq:Uexist-2}
\end{equation}
from which the claim follows by comparing \eqref{eq:r-requirement}, \eqref{eq:Uexist-1} and \eqref{eq:Uexist-2}.  To derive \eqref{eq:Uexist-2}, notice that for any $v_1, v_2 \in \mathrm{supp}(E^\prime)$, $\mathsf{B}_{r^\prime}(v_1)\cap\mathsf{B}_{r^\prime}(v_2)=\emptyset$ if $r^\prime = \frac{1}{2}(r-1)$,  because $E^\prime \subset \mathcal{U}$.  At the same time, so long as $|\mathrm{supp}(E^\prime) \cap C| \ge 2$, we must have $|\mathsf{B}_{r^\prime}(v_1)\cap C| \ge \frac{1}{2}(r+1)$, because $C$ is connected.  Therefore, \begin{equation}
    \left|\mathrm{supp}(E^\prime)\cap C \right| \le \frac{2}{r+1}\sum_{v\in E^\prime} \left|\mathrm{supp}\left(\mathsf{B}_{r^\prime}(v)\right)\cap C\right| = \frac{2}{r+1} \left| C \cap \bigcup_{v\in E^\prime} \mathsf{B}_{r^\prime}(v)\right|\le \frac{2}{r+1}|C|,
\end{equation}
implying \eqref{eq:Uexist-2}.
\end{proof}

\begin{defn}[Modified repair channel and re-insertion channel] \label{def:modified-repair}
    Given a re-insertion set $\mathcal{U}$, we define a \textbf{modified repair channel} $\widetilde{\mathcal{R}}$ as follows.   Pick an arbitrary Pauli operator $T_u \in \lbrace X_u,Y_u,Z_u\rbrace$ for each $u\in \mathcal{U}$ for which\footnote{For any quantum code of interest, $\overline{\mathcal{S}}_u \ne \emptyset$ is automatic for any $T_u$.  AI helpfully reminds us that in principle we could use this technology for more generic problems with single-qubit stabilizers, for which this condition becomes necessary.} \begin{equation}
        \overline{\mathcal{S}}_u  := \left\lbrace S_j : S_jT_u = -T_uS_j  \right\rbrace \ne \emptyset .
    \end{equation}
    Recall that $S_j$ are the generators of the stabilizer group from Definition \ref{def:code}.   Define the projector \begin{equation}
        \mathcal{Q}_u := \prod_{S\in \overline{\mathcal{S}}_u}\frac{I+S}{2},
    \end{equation}
    which projects onto states where all of the checks that detect $T_i$ are not violated.   Then we choose\footnote{Here $\mathcal{A}^{\circ m}$ denotes channel $\mathcal{A}$ applied $m$ times: e.g. $\mathcal{A}^{\circ 2}(\rho) = \mathcal{A}(\mathcal{A}(\rho))$.} \begin{equation}
        \widetilde{\mathcal{R}} := \sum_\lambda \widetilde{\mathcal{R}}_\lambda  := \sum_{\lambda} \mathcal{A}^{\circ m_\lambda}\circ \mathcal{R}_\lambda 
    \end{equation}
    where $\lambda$ are the elements of the repair catalog (Definition \ref{def:repair}), \begin{equation}
        m_{\lambda=(A,R)} := \lfloor \kappa |A|\rfloor,  \label{eq:def_m_lambda}
    \end{equation} 
    for some $\kappa>0$ to be chosen later, $\mathcal{R}_\lambda$ was given in \eqref{eq:def_Rlambda}, and $\mathcal{A}$ is the \textbf{re-insertion channel}: \begin{equation}
        \mathcal{A}(\rho) := \frac{1}{|\mathcal{U}|}\sum_{u\in \mathcal{U}} \left[ (I-\mathcal{Q}_u)\rho(I-\mathcal{Q}_u) + T_u \mathcal{Q}_u \rho \mathcal{Q}_u T_u  \right]. \label{eq:def_mathcal_A}
    \end{equation}
\end{defn}
\noindent It is straightforward to check that both $\widetilde{\mathcal{R}}$ and $\mathcal{A}$ are indeed quantum channels.   The role of $\mathcal{A}$ is to add some number of sparse errors into the system.  We now make a crucial observation:
\begin{cor} \label{cor:stay-in}
    Acting with $\mathcal{A}$ cannot take inner bottleneck states out of their well.  For any integer $m$, \begin{equation}
        \mathcal{A}^{\circ m}(P_{\mathrm{in}} \rho P_{\mathrm{in}}) = P_{\mathrm{out}} \mathcal{A}^{\circ m}(P_{\mathrm{in}} \rho P_{\mathrm{in}}) P_{\mathrm{out}}.
    \end{equation}
\end{cor}
\begin{proof}
    Follows immediately from Proposition \ref{prop:stay-in} and Definition \ref{def:modified-repair}.
\end{proof}

The final result in this subsection is a very useful lemma which captures our Peierls intuition:  namely, the number of states that have a very low number $s$ of violated checks in $H_0$ grows very quickly.  We will phrase this in a way which may be quite roundabout at first:  the re-insertion channel $\mathcal{A}^{\circ m}$ acts on the identity to mostly increase the number of violated checks.  However, this way of writing the Peierls intuition will prove useful in the eventual proof of Theorem \ref{thm:qpc}.
    \begin{lem}\label{lem:Qa}
        Define the projector $Q_s$ onto states with at most $s$ violated stabilizers in the Hamiltonian $H_0$:  \begin{equation}
            Q_s := \mathbb{I}(H_0 \le s)
        \end{equation} For any $s$, 
        \begin{equation} \label{eq:AmI}
            \mathcal{A}^{\circ m}(I) \le \left(\frac{2s}{c_{\mathcal{U}} n}\right)^m Q_s + 2^m (I-Q_s).
        \end{equation}
    \end{lem}
    \begin{proof}
    First consider the case of $m=1$.  We have the following simple identity:\begin{equation} \label{eq:AI-action}
        \mathcal{A}(I) = \frac{1}{c_{\mathcal{U}}n}\sum_{u\in\mathcal{U}}(I-\mathcal{Q}_u)\left[I+ T_u \mathcal{Q}_u T_u  \right](I-\mathcal{Q}_u).
    \end{equation}
    We can safely put the projectors $I-\mathcal{Q}_u$ around each term because either we already had $\mathcal{Q}_u=0$ (first term) or after applying the error $T_u$ we violate it (second term).  Since $\lVert I+T_u\mathcal{Q}_u T_u\rVert \le 2$ by the triangle inequality, we have that for any state $|\psi\rangle$, \begin{equation}
        \langle \psi|\mathcal{A}(I)|\psi\rangle \le \frac{1}{c_{\mathcal{U}}n}\sum_{u\in\mathcal{U}} 2\langle \psi|I-\mathcal{Q}_u|\psi\rangle.
    \end{equation}
    At this point, there are two bounds that we can use.  Firstly, we can use that $\langle \psi|(I-\mathcal{Q}_u)|\psi\rangle \le \langle \psi|\psi\rangle $ to find
    \begin{equation}
        \mathcal{A}(I) \le 2I. \label{eq:Ale2}
    \end{equation}
    Secondly, we can use the fact that \begin{equation}
        \langle \psi|I-\mathcal{Q}_u|\psi\rangle \le \sum_{S \in \overline{\mathcal{S}_u}} \langle \psi| \frac{I-S}{2}|\psi\rangle . \label{eq:Qu_proj_bound}
    \end{equation}
    From the construction of the re-insertion set $\mathcal{U}$, no stabilizer $S$ can be shared by two different $\overline{S}_u$.  Therefore using \eqref{eq:Qu_proj_bound}, we find that  \begin{equation}
       \frac{1}{c_{\mathcal{U}}n}\sum_{u\in\mathcal{U}} (I-\mathcal{Q}_u) \le \frac{H_0}{c_{\mathcal{U}}n}.
    \end{equation}

A final clever identity is that for any (non-normalized) $\rho$, \begin{equation} \label{eq:QsAQs}
        Q_s \mathcal{A}(\rho)Q_s = Q_s \mathcal{A}(Q_s \rho Q_s)Q_s.
    \end{equation}
    Indeed, by construction, $\mathcal{A}$ can only increase the number of violated checks by adding errors when it detects no checks are violated.  From \eqref{eq:AI-action}, we see that every net term in $\mathcal{A}(I)$ commutes with every stabilizer $S\in\mathcal{S}$.  As such, we have the following useful identity: \begin{align} \label{eq:QIQ}
        (Q_s + (I-Q_s))\mathcal{A}(I) &= Q_s\mathcal{A}(I)Q_s + (I-Q_s)\mathcal{A}(I)(I-Q_s) \le Q_s \frac{2H_0}{c_{\mathcal{U}}n}Q_s + 2(I-Q_s)  \notag \\
        &\le \frac{2s}{c_{\mathcal{U}}n}Q_s + 2(I-Q_s).
    \end{align}
    Now apply the same tricks to $\mathcal{A}^{\circ m}(I)$; since it again commutes with every stabilizer we may write $\mathcal{A}^{\circ m}(I) = Q_s \mathcal{A}_{\le s} + (I-Q_s)\mathcal{A}_{>s}$ for operators $\mathcal{A}_{\le s}$ and $\mathcal{A}_{>s}$.   \eqref{eq:Ale2} shows that $\lVert \mathcal{A}_{>s} \rVert \le 2^m$, while \eqref{eq:QIQ} shows that $\lVert \mathcal{A}_{\le s}\rVert \le (2s/c_{\mathcal{U}}n)^m$.  Hence we obtain \eqref{eq:AmI}.
    \end{proof}

    \subsection{The modified repair channel lowers the average energy}
    
Let us now see what happens to the energy under the (modified) repair map.  To do this, it is useful to think of the unital (adjoint) channel's action on the Hamiltonian, $\widetilde{\mathcal{R}}^\dagger(H)$.  The goal is then to prove the following bound.

 \begin{lem}\label{lem:repair-H}
        The following operator identity holds for any $\theta>\theta_0>y$: \begin{equation}
        \widetilde{\mathcal{R}}^\dagger(H) \le H - C_{\mathcal{R}}\overline{A} +\frac{1}{\chi} \frac{\mathrm{e}^{-(\theta_0-y)\ell}}{1-\mathrm{e}^{-(\theta_0-y)}}I, \label{eq:repair-H}
    \end{equation}
    where we define the constant \begin{equation}\label{eq:def_CR}
        C_{\mathcal{R}}:= \frac{\theta -\theta_0}{\chi} -\left(2 + (\chi\Delta_{\mathrm{B}}q)^2 (1+z)4^q \mathrm{e}^{4\chi \Delta_{\mathrm{B}}q}\right)\epsilon - \kappa (\Delta_{\mathrm{B}}+3\epsilon (z+1)) .
    \end{equation}
    \end{lem} 
    \begin{proof}
Recall that $\widetilde{\mathcal{R}}$ corresponds to (loosely) first applying repairs  $\mathcal{R}_\lambda$, followed by re-insertions $\mathcal{A}$.   The adjoint will first apply re-insertions, then repair.   So it makes sense to first evaluate $\mathcal{A}^\dagger(H)$.  The result is given by the following proposition: 
\begin{prop}\label{prop:A-on-H}
    The re-insertion channel acts on $H$ as \begin{equation}
        (\mathcal{A}^\dagger)^{\circ m}(H) \le H + mhI \label{eq:AdaggerH}
    \end{equation}
    where \begin{equation}
        h := 3\epsilon (z+1) + \Delta_{\mathrm{B}}.
    \end{equation}
\end{prop}
\begin{proof}
    It suffices to check \eqref{eq:AdaggerH} for $m=1$; if it holds for $m=1$, then by induction, \begin{equation}
        \mathcal{A}^\dagger \left(\left(\mathcal{A}^\dagger\right)^{\circ(m-1)}(H)\right) \le \mathcal{A}^\dagger \left(H + (m-1)hI)\right) = (m-1)hI + \mathcal{A}^\dagger (H) \le H+mhI.
    \end{equation}
    To check the identity at $m=1$, we write $\mathcal{A}^\dagger(H) = \mathcal{A}^\dagger(H_0) + \epsilon \mathcal{A}^\dagger(V)$ and analyze the two terms separately.   Starting with the second term, 
    \begin{equation}
        \mathcal{A}^\dagger(V) = V +  \frac{1}{c_{\mathcal{U}}n}\sum_{u\in\mathcal{U}}\left((I-\mathcal{Q}_u)V(I-\mathcal{Q}_u) + \mathcal{Q}_u T_uVT_u\mathcal{Q}_u  - V\right). \label{eq:AdaggerV}
    \end{equation}
    Suppose that a term in $V$ acts neither on qubit $u$ nor on any qubit adjacent to $u$:  $[\mathcal{Q}_u,V]=[T_u,V]=0$.   Then it is straightforward to see that the object in parentheses in \eqref{eq:AdaggerV} cancels for this $u$.  Concretely, we see that \begin{align}
        \left\lVert \sum_{X\subset \mathcal{V} \; : \; X\cap \partial u\ne  \emptyset } \left[(I-\mathcal{Q}_u)V_X(I-\mathcal{Q}_{u}) + \mathcal{Q}_u T_uV_XT_u\mathcal{Q}_u  - V_X\right] \right\rVert &\le 3\sum_{X\subset \mathcal{V} \; : \; X\cap \partial u\ne  \emptyset}\lVert V_X\rVert \notag \\
        &\le 3(z+1),
    \end{align}where the first inequality is the triangle inequality and the second comes from Proposition \ref{prop:extensive}; here $X\cap \partial u$ denotes that $X$ and $u$ overlap on at least one check, using the adjacency graph induced by the checks as in Definition \ref{def:interaction_graph}.  For any Hermitian operator $V$ we may write $V \le \lVert V\rVert \cdot I$, so \begin{equation}
        \mathcal{A}^\dagger(V)  \le V+\frac{|\mathcal{U}|}{c_{\mathcal{U}}n}\cdot 3(z+1) I =V+ 3(z+1)I.
    \end{equation}
    Now return to the first term.  If we define $t_u$ to be the number of checks flipped by the error $T_u$, then a direct calculation shows that \begin{equation}
        \mathcal{A}^\dagger(H_0) = H_0 + \frac{1}{c_{\mathcal{U}}n} \sum_{u\in \mathcal{U}} t_u \mathcal{Q}_u \le H_0 + \max_u (t_u) \cdot I = H_0 + \Delta_{\mathrm{B}}\cdot I.
    \end{equation}
    Combining these results we obtain \eqref{eq:AdaggerH}.
\end{proof}

Now let us see what this does more generally: \begin{equation}
    \widetilde{\mathcal{R}}^\dagger(H) = \sum_{\lambda } \mathcal{R}_\lambda^\dagger \circ \left(\mathcal{A}^\dagger \right)^{\circ m_\lambda} (H) \le \sum_\lambda \mathcal{R}_\lambda^\dagger \left(H + m_\lambda hI \right).
\end{equation}
On its own, $\mathcal{R}_\lambda$ is not a channel so $\mathcal{R}_\lambda^\dagger$ is not unital.  Nevertheless, from Definition \ref{def:repair}, we see that \begin{equation}
    \mathcal{R}_\lambda^\dagger(I) = F_\lambda^2 = \sum_\tau p_\tau(\lambda)P_\tau .
\end{equation}
We see from \eqref{eq:def_m_lambda} that \begin{equation}
        \widetilde{\mathcal{R}}^\dagger (H) \le \mathcal{R}(H) +  h\kappa \sum_{\lambda=(A,R)} \sum_\tau  |A| p_\tau(\lambda)P_\tau = \mathcal{R}^\dagger (H) +  h\kappa\overline{A} \label{eq:widetildeRH}
    \end{equation}
    
    Happily then, we can now analyze $\mathcal{R}^\dagger(H)$ on its own. Again, it is useful to separate out the analysis by what happens to $\mathcal{R}^\dagger(H_0)$ and $\mathcal{R}^\dagger(\epsilon V)$ separately.   Consider first \begin{align}
    \mathcal{R}^\dagger( H_0 ) &= \sum_{\lambda=(A,R)} F_\lambda R H_0 RF_\lambda =  \sum_{\lambda=(A,R)} F_\lambda^2 \left( H_0 + \sum_{S_j : \lbrace S_j , R \rbrace = 0 } S \right) \notag \\
    &= H_0 - \sum_{\lambda = (A,R)}\sum_\tau p_\tau(\lambda) u_\tau(\lambda) P_\tau  \notag \\
    &=: H_0 - \sum_{\tau} \overline{U}_\tau P_\tau  =: H_0 - \overline{U}. \label{eq:Rchannel-H0}
\end{align}   We used that $[F_\lambda,H_0] = [F_\lambda,S]=0$ to simplify, along with \eqref{eq:Flambda2}.  The second line further uses that the sum over $S$ that the repair flipped is given by minus the difference of flagged stabilizers before and after the repair, which is exactly $u_\tau(\lambda)$ in syndrome sector $P_\tau$.  The third line defines $\overline{U}_\tau = \mathbb{E}_p[u_\tau]$ as the average number of restored checks by the repair.   Similarly, \begin{equation}
    \mathcal{R}^\dagger(V) = \sum_\lambda F_\lambda R VRF_\lambda = \sum_\lambda F_\lambda \left(R[V,R] + V\right)F_\lambda.
\end{equation}
From Proposition \ref{prop:extensive}, we know that $R[V,R]$ is Hermitian with $\lVert R[V,R]\rVert \le 2|R|$.  
We see that\footnote{This inequality is a matrix inequality: $A \le B$ implies $\mathrm{tr}(\rho A) \le \mathrm{tr}(\rho B)$ for any density matrix $\rho$.} \begin{equation}
    -2\overline{R}\le \mathcal{R}^\dagger(V) - \sum_\lambda F_\lambda VF_\lambda  \le 2\overline{R}.\label{eq:Rchannel-V}
\end{equation}
Combining \eqref{eq:Rchannel-H0} and \eqref{eq:Rchannel-V}, we get \begin{equation}
   -\overline{U}-2\epsilon \overline{R} \le \mathcal{R}^\dagger(H) - H_0 - \epsilon  \sum_\lambda F_\lambda VF_\lambda \le -\overline{U}+2\epsilon \overline{R}
\end{equation}

We will see in Lemma \ref{lem:RU} that $\overline{U}$ and $\overline{R}$ are always of comparable order inside the well, meaning that we just need to control the $F_\lambda VF_\lambda$ term.  Using the useful identity \begin{equation}
    F_\lambda V F_\lambda = \frac{1}{2}\left\lbrace F_\lambda^2, V\right\rbrace - \frac{1}{2} \left[ F_\lambda, \left[F_\lambda, V\right]\right] \label{eq:FVF-identity}
\end{equation}
along with \eqref{eq:Flambda2}, we find \begin{equation}
    \sum_\lambda F_\lambda VF_\lambda = V - \frac{1}{2}\sum_\lambda \left[ F_\lambda, \left[F_\lambda, V\right]\right] = V - W. \label{eq:Vsqrtp-bound}
\end{equation}
where \begin{equation}
 W :=\frac{1}{2} \sum_{\tau,\tau^\prime}\sum_{\lambda} P_\tau VP_{\tau^\prime} \left(\sqrt{p_\tau(\lambda)} - \sqrt{p_{\tau^\prime}(\lambda)}\right)^2. \label{eq:def-W}
\end{equation}
As such, after using \eqref{eq:Flambda2} to simplify the sum over $\lambda$ for the the first term in \eqref{eq:FVF-identity}, we end up at \begin{equation}
    -\overline{U}-2\epsilon \overline{R} \le \mathcal{R}^\dagger(H)-H+ \epsilon W \le -\overline{U} + 2\epsilon \overline{R}. \label{eq:RHminusH}
\end{equation}
In order to bound $W$, we invoke the following lemma:

\begin{lem}\label{lem:W_bound}
    The following operator inequalities hold: \begin{equation}
      -C  \overline{R}  \le W \le C  \overline{R} \label{eq:W_bound}
    \end{equation}
    where  \begin{equation}\label{eq:def_C}
        C := (1+z) (\chi \Delta_{\mathrm{B}}q)^2 \mathrm{e}^{4\chi \Delta_{\mathrm{B}}q}4^q.
    \end{equation}
\end{lem}

\begin{proof}
    The first step is the following useful result:
    \begin{lem}
    For any $\tau,\tau^\prime$ with $P_\tau V P_{\tau^\prime} \ne 0$,  \begin{equation}
        \sum_\lambda \left[\sqrt{p_\tau(\lambda)} - \sqrt{p_{\tau^\prime}(\lambda)} \right]^2 \le (\chi \Delta_{\mathrm{B}}q)^2 \mathrm{e}^{4\chi \Delta_{\mathrm{B}}q} \sum_{\lambda = (A,R) : (\tau \triangle \tau^\prime) \cap \sigma(R) \ne \emptyset} p_\tau(\lambda). \label{eq:Delta_Bq}
    \end{equation}
\end{lem}
\begin{proof}
    Consider the following interpolation of probabilities between $\tau$ ($x=0$) and $\tau^\prime$ ($x=1$): letting\begin{equation}
        a_{\lambda=(A,R)} := u_\tau(R) - u_{\tau^\prime}(R) , 
    \end{equation}
    we see that \begin{equation}
        p_{\tau}(\lambda;x):= \dfrac{\mathrm{e}^{\chi u_\tau(R) - \theta |A| - \nu |R| -x\chi a_\lambda}}{\displaystyle \sum_{\lambda^\prime = (A^\prime, R^\prime)} \mathrm{e}^{\chi  u_\tau(R^\prime) - \theta |A^\prime| - \nu |R^\prime|-x\chi a_{\lambda^\prime}}}  \label{eq:ptaulambdax}
    \end{equation}
    First notice that \begin{equation}
       \left(\sqrt{p_{\tau^\prime}}- \sqrt{p_\tau}\right)^2 = \left|\int\limits_0^1 \mathrm{d}x \; 1 \cdot \partial_x \sqrt{p} \right|^2 \le 1\cdot \int\limits_0^1 \mathrm{d}x \; |\partial_x\sqrt{p}|^2 \label{eq:cauchy-schwarz-p}
    \end{equation}
    where the inequality is Cauchy-Schwarz.  To evaluate this integral, letting  we see that $\partial_x \sqrt{p_\tau} = \partial_xp_\tau / 2\sqrt{p_\tau}$ with  \begin{equation}
        \frac{\partial_x p_\tau(\lambda)}{\chi} = - a_\lambda p_\tau(\lambda) + p_\tau(\lambda) \sum_{\lambda^\prime } a_{\lambda^\prime}p_\tau(\lambda^\prime) = -(a_\lambda - \mathbb{E}_p[a])p_\tau(\lambda). \label{eq:dxplambda}
    \end{equation}
Next, note the useful observation that if the Hamiltonian is $q$-local, the worst case scenario is that $\tau$ and $\tau^\prime$ differ by $\Delta_{\mathrm{B}}q$ violated checks, and if $\sigma(R)$ reverses whether $\tau$ or $\tau^\prime$ has more violated checks, we see that \begin{equation}
        |a_\lambda| \le 2\Delta_{\mathrm{B}}q. \label{eq:a_lambda_ineq}
    \end{equation}
    As such, we may easily bound \eqref{eq:ptaulambdax} by setting $a_\lambda = -2\Delta_{\mathrm{B}}q$ in the numerator, and $a_\lambda = +2\Delta_{\mathrm{B}}q$ in the denominator, leading to \begin{equation}
        p_\tau(\lambda;x) \le p_\tau(\lambda) \mathrm{e}^{4\Delta_{\mathrm{B}}q}. \label{eq:ptaulambdainequality}
    \end{equation} 
    Lastly, directly from the definition of $a_\lambda$ and $u_\tau(\lambda)$, we have that $a_\lambda=0$ if $(\tau \triangle \tau^\prime)\cap \sigma(R)=\emptyset$.  Combining \eqref{eq:cauchy-schwarz-p},  \eqref{eq:dxplambda},  and \eqref{eq:ptaulambdainequality}, we find:  \begin{align}
        \sum_\lambda \left[\sqrt{p_\tau(\lambda)} - \sqrt{p_{\tau^\prime}(\lambda)} \right]^2 &\le \frac{\chi^2}{4}\sum_\lambda \int\limits_0^1\mathrm{d}x \; p_\tau (\lambda;x) ( a_\lambda - \mathbb{E}[a_\lambda])^2   \notag \\
        &\le \frac{\chi^2}{4}\sum_\lambda \int\limits_0^1\mathrm{d}x \; p_\tau (\lambda;x) a_\lambda^2  \le \frac{\chi^2}{4}\sum_\lambda p_\tau (\lambda;0) \mathrm{e}^{4\chi \Delta_{\mathrm{B}}q} a_\lambda^2 \notag \\
        &\le  \chi^2 \mathrm{e}^{4\chi \Delta_{\mathrm{B}}q} (\Delta_{\mathrm{B}}q)^2 \sum_{\lambda = (A,R) : (\tau \triangle \tau^\prime) \cap \sigma(R) \ne \emptyset} p_\tau(\lambda)\label{eq:sum_lambda_a_lambda}
    \end{align}
which is \eqref{eq:Delta_Bq}.
\end{proof}

Combining \eqref{eq:Vsqrtp-bound} with \eqref{eq:Delta_Bq} we find \begin{align}
     \lVert   W  P_\tau \rVert  &=  \left\lVert  \sum_{\tau^\prime} P_{\tau^\prime} V P_\tau \cdot  \sum_\lambda  \left(\sqrt{p_\tau(\lambda)} - \sqrt{p_{\tau^\prime} (\lambda)}\right)^2\right\rVert  \notag \\
     &\le C\left\lVert  \sum_{\tau^\prime : \tau^\prime \ne \tau } P_{\tau^\prime} V P_\tau \cdot \sum_{\lambda = (A,R) : (\tau \triangle \tau^\prime) \cap \sigma(R) \ne \emptyset} p_\tau(\lambda)  \right\rVert. 
\end{align}
In the second line, we use the fact that for $\tau=\tau^\prime$ the difference in square roots was already zero, so we only consider $\tau^\prime \ne \tau$.  Now, we can rearrange the sums over $\tau^\prime$ and $\lambda$, along with applying the triangle inequality, to find that \begin{align}
    \sum_{\tau^\prime} \lVert  P_{\tau^\prime}  W  P_\tau \rVert  &\le  (\chi \Delta_{\mathrm{B}}q)^2 \mathrm{e}^{4\chi \Delta_{\mathrm{B}}q}  \sum_{\lambda=(A,R)} p_\tau(\lambda) \sum_{\tau^\prime : (\tau \triangle \tau^\prime)\cap \sigma(R) \ne \emptyset}  \left\lVert P_{\tau^\prime}VP_\tau \right\rVert \notag \\
    &\le (\chi \Delta_{\mathrm{B}}q)^2 \mathrm{e}^{4\chi \Delta_{\mathrm{B}}q}  \sum_{\lambda=(A,R)} p_\tau(\lambda) \sum_{X\subset \mathcal{V} : X\cap \mathrm{supp}(\sigma(R)) \ne \emptyset } 4^{|X|} \lVert V_X\rVert  \notag \\
    &\le (1+z)(\chi \Delta_{\mathrm{B}}q)^2 \mathrm{e}^{4\chi \Delta_{\mathrm{B}}q}4^q \overline{R}_\tau .
\end{align}
In the second step, we used that each $V_X$ can contribute to at most $4^q$ different syndromes (if all errors are non-degenerate).  In the last step we used Proposition \ref{prop:extensive} along with \eqref{eq:def_overlineR} and $|X|\le q$ if $V_X \ne 0$.  The extra factor of $1+z$ comes from the fact that $X$ may overlap with $\mathrm{supp}(\sigma(R))$ even if $X$ and $R$ do not overlap; so long as there is a shared check between $X$ and $R$ the term $V_X$ can contribute to the sum.  Now, for any $|\psi\rangle$, defining $c_\tau^2 := \langle \psi|P_\tau|\psi\rangle $ and $|\psi_\tau\rangle := c_\tau^{-1} P_\tau |\psi\rangle $, \begin{align}  \label{eq:W_bound_2}
    |\langle \psi| W|\psi\rangle | &\le \left|\sum_{\tau,\tau^\prime} c_\tau c_{\tau^\prime} \langle  \psi_{\tau^\prime}|W|\psi_\tau\rangle\right| \le \sum_{\tau,\tau^\prime} c_\tau c_{\tau^\prime} \lVert P_{\tau^\prime}WP_\tau\rVert  \notag \\
    &\le \sum_\tau c_\tau^2 \sum_{\tau^\prime }\lVert P_{\tau^\prime}WP_\tau\rVert  \le (1+z)(\chi \Delta_{\mathrm{B}}q)^2 \mathrm{e}^{4\chi \Delta_{\mathrm{B}}q} 4^q\sum_\tau c_\tau^2 R_\tau  = C\langle \psi|\overline{R}|\psi\rangle
\end{align}
where the second line used the inequality $2c_\tau c_{\tau^\prime} \le c_\tau^2 + c_{\tau^\prime}^2$ and, since $W$ is symmetric, $\lVert P_\tau WP_{\tau^\prime}\rVert = \lVert P_{\tau^\prime}WP_\tau\rVert $, and the last line uses \eqref{eq:def_C}.  Since \eqref{eq:W_bound_2} holds for all states and $W$ is symmetric, we deduce the operator inequality \eqref{eq:W_bound}.
\end{proof}
  \eqref{eq:AR-inequality} allows us to replace $\overline{R}$ with $\overline{A}$ in a bound, but we need to still relate $\overline{U}$ to $\overline{A}$ first.  The following final lemma achieves this:
\begin{lem}\label{lem:RU}
    The following inequality holds for any $\theta>\theta_0>y$:  \begin{equation}
       \chi  \overline{U} \ge (\theta-\theta_0)\overline{A} - \frac{\mathrm{e}^{-(\theta_0-y)\ell}}{1-\mathrm{e}^{-(\theta_0-y)}}I  \label{eq:RU}
    \end{equation}
    \end{lem}
    \begin{proof} All matrices in \eqref{eq:RU} are simultaneously diagonalized in the syndrome basis, so it suffices to verify it for each $\tau$.  
        This proof uses intuition from statistical mechanics, in particular the observation that $p_\tau(\lambda)$ looks like a maximum entropy distribution, analogous to a thermal/Gibbs state.  Let $\mathsf{H}(p)$ denote the Shannon entropy of probability distribution $p$.  We have the following elegant formula (analogous to the definition of free energy), which follows from a simple calculation: \begin{equation}
            \mathsf{H}(p_\tau) = \log Z_\tau + \nu \overline{R}_\tau + \theta \overline{A}_\tau - \chi \overline{U}_\tau. \label{eq:Shannon-ptau}
        \end{equation}
        Now consider the following trial probability distribution: \begin{equation}
            q(\lambda=(A,R)) := \frac{\mathrm{e}^{-\theta_0|A|-\nu|R|}}{Z_q}
        \end{equation}
        where the normalization factor $Z_q$ is readily bounded using Corollary \ref{cor:exp-bound}: \begin{equation}
            1 \le Z_q \le 1 + \frac{\mathrm{e}^{-(\theta_0-y)\ell}}{1-\mathrm{e}^{-(\theta_0-y)}}. \label{eq:Zq-bound}
        \end{equation}
        Compute the Kullback-Leibler divergence: \begin{equation}
            0 \le D_{\mathrm{KL}}(p_\tau \lVert q) = \log Z_q + \theta_0 \overline{A}_\tau + \nu\overline{R}_\tau - \mathsf{H}(p_\tau) . \label{eq:KLdiv}
        \end{equation}
        Combining \eqref{eq:Zsigmage1} with \eqref{eq:Shannon-ptau}, \eqref{eq:Zq-bound} and \eqref{eq:KLdiv}, we obtain \eqref{eq:RU}.  
    \end{proof}

   Finally, we obtain \eqref{eq:repair-H} by combining \eqref{eq:AR-inequality}, \eqref{eq:widetildeRH}, \eqref{eq:RHminusH}, Lemma \ref{lem:W_bound}, and Lemma \ref{lem:RU}.
    \end{proof}

    In a nutshell, Lemma \ref{lem:repair-H} shows that $\widetilde{\mathcal{R}}$ tends to lower the energy $H$, whenever repairs are frequent -- so long as the coefficients $\theta$, $\theta_0$, $\kappa$ and $\epsilon$ are suitably chosen.   Practically speaking, the proof of Theorem \ref{thm:qpc} will find the following corollary a little more useful, although it is a little less intuitive: \begin{cor}\label{cor:repair-H}
        Keeping only the contributions $\lambda \ne \emptyset$ to the modified repair channel, \begin{equation}
            \sum_{\lambda \ne \emptyset} \widetilde{\mathcal{R}}_\lambda^\dagger(H) \le \frac{1}{2}\lbrace P_{\mathrm{r}}, H\rbrace  - C_{\mathcal{R}} \overline{A} +\frac{1}{\chi} \frac{\mathrm{e}^{-(\theta_0-y)\ell}}{1-\mathrm{e}^{-(\theta_0-y)}}I \label{eq:cor-repair-H}
        \end{equation}
        where $P_{\mathrm{r}}$ is the positive repair probability operator: \begin{equation}
            P_{\mathrm{r}} := \sum_{\lambda \ne \emptyset }F_\lambda^2 = \sum_{\tau } (1-p_\tau(\emptyset)) P_\tau .
        \end{equation}
    \end{cor}
    \begin{proof}
        Neglecting $\lambda=\emptyset$ only changes two small things in the proof of Lemma \ref{lem:repair-H}.  Firstly, we cannot remove the anticommutator term in \eqref{eq:FVF-identity}, explaining the first term in \eqref{eq:cor-repair-H}.  Removing $\lambda=\emptyset $ from the sum in \eqref{eq:def-W} decreases the magnitude of the coefficients in $W$, so the inequality in Lemma \ref{lem:W_bound} continues to hold unchanged, which is why the remaining terms in \eqref{eq:cor-repair-H} are identical to \eqref{eq:repair-H}.
    \end{proof}

 \subsection{Proof of Theorem \ref{thm:qpc}}
We are now ready to collect all of the ingredients together to demonstrate the microcanonical quantum Peierls condition in Theorem \ref{thm:qpc}.   The basic strategy of the proof is to evaluate the average energy change after a repair, when a repair is made.  It is easiest to do this with unnormalized states as follows: define  \begin{subequations}
    \begin{align}
        \omega &:= \sum_{\lambda \ne \emptyset } \mathcal{A}^{\circ m_\lambda}\left( \mathcal{R}_\lambda(\rho)\right), \\
        \omega_{\mathrm{in}} &:= \sum_{\lambda \ne \emptyset } \mathcal{A}^{\circ m_\lambda} \left( P_{\mathrm{in}} \mathcal{R}_\lambda(\rho) P_{\mathrm{in}} \right).
    \end{align}
\end{subequations}
Namely, $\omega$ differs from $\omega_{\mathrm{in}}$ in that the latter forces the repaired state to be in the inner bottleneck before adding clusters with the re-insertion channel.   These states are quite close in 1-norm:
\begin{lem}\label{lem:omega-compare}
   If \begin{equation}
    p_{\mathrm{r}} := \sum_{\lambda \ne \emptyset }\mathrm{tr}\left(\mathcal{R}_\lambda(\rho) \right) = \mathrm{tr}(\omega) = \mathrm{tr}\left(P_{\mathrm{r}}\rho\right) \label{eq:def_pr}
\end{equation} 
is the probability that a repair is made during the repair channel, then  \begin{equation}
        \lVert \omega - \omega_{\mathrm{in}}\rVert_1 \le 2\sqrt{p_{\mathrm{r}}\delta_{\mathrm{r}}}. \label{eq:deltaomega}
    \end{equation}
\end{lem}
\begin{proof}
    Notice that \begin{equation}
        \left\lVert \omega - \omega_{\mathrm{in}} \right\rVert_1  =  \left\lVert \sum_{\lambda \ne \emptyset } \mathcal{A}^{\circ m_\lambda}\left( \mathcal{R}_\lambda(\rho) - P_{\mathrm{in}} \mathcal{R}_\lambda(\rho) P_{\mathrm{in}} \right) \right\rVert_1  \le \sum_{\lambda \ne \emptyset }\left\lVert  \mathcal{R}_\lambda(\rho) - P_{\mathrm{in}} \mathcal{R}_\lambda(\rho) P_{\mathrm{in}}  \right\rVert_1  \label{eq:omegaomegain1norm}
    \end{equation}
    \begin{lem}\label{lem:proj-trick}
        For any positive operator $X$ and projector $P$, \begin{equation}
            \lVert X - PXP\rVert_1 \le 2\sqrt{\mathrm{tr}(X)\mathrm{tr}((I-P)X)}. \label{eq:XminusPXP1norm}
        \end{equation}
    \end{lem}
    \begin{proof}
       By H\"older's inequality,  \begin{align}
            \lVert X - PXP\rVert_1 &= \lVert (I-P)X + PX(I-P) \rVert_1 \notag \\
            &\le \lVert (I-P)\sqrt{X} \rVert_2 \lVert \sqrt{X} \rVert_2  + \lVert (I-P)\sqrt{X} \rVert_2 \lVert \sqrt{X}P \rVert_2 \notag \\
            &\le 2\sqrt{\mathrm{tr}(X) \mathrm{tr}((I-P)X(I-P))}
       \end{align}
       which is equivalent to \eqref{eq:XminusPXP1norm}.  The last step uses the simple identity $\lVert \sqrt{X}P\rVert_2 \le \lVert \sqrt{X}\rVert_2$ as well.
    \end{proof}
    Combining Lemma \ref{lem:proj-trick} with \eqref{eq:omegaomegain1norm} we see that \begin{align}
        \left\lVert \omega - \omega_{\mathrm{in}} \right\rVert_1  &\le 2\sum_{\lambda \ne \emptyset }\sqrt{\mathrm{tr}(\mathcal{R}_\lambda(\rho)) \mathrm{tr}((I-P_{\mathrm{in}})\mathcal{R}_\lambda(\rho)) }  \notag \\
        &\le 2\sqrt{\left(\sum_{\lambda \ne \emptyset }\mathrm{tr}(\mathcal{R}_\lambda(\rho))\right)\left(\sum_{\lambda \ne \emptyset }\mathrm{tr}((I-P_{\mathrm{in}})\mathcal{R}_\lambda(\rho))\right)}. \label{eq:wwin1}
    \end{align} 
      Using Lemma \ref{lem:repair-2-cases} and the fact that $\rho = P_{\mathrm{out}}\rho P_{\mathrm{out}}$, observe that \begin{equation}
   \sum_{\lambda \ne \emptyset} \mathrm{tr}\left((I-P_{\mathrm{in}}) \mathcal{R}_\lambda (P_{\mathrm{out}}\rho P_{\mathrm{out}})\right)  \le \delta_{\mathrm{r}}\mathrm{tr}(P_{\mathrm{out}}\rho) - \mathrm{tr}((I-P_{\mathrm{in}})F_\emptyset P_{\mathrm{out}} \rho P_{\mathrm{out}} F_\emptyset) \le \delta_{\mathrm{r}}. \label{eq:deltar-bound}
\end{equation}
Combining \eqref{eq:def_pr}, \eqref{eq:wwin1} and \eqref{eq:deltar-bound} we obtain \eqref{eq:deltaomega}.
\end{proof}

In what follows, it will be useful to define \begin{equation}
    a := \mathrm{tr}\left(\overline{A}\rho\right)  \ge \ell p_{\mathrm{r}} \label{eq:a-ineq-pr}
\end{equation} 
along with \begin{equation}
    w := \mathrm{tr}\left(H\omega \right).
\end{equation}
Corollary \ref{cor:repair-H} implies that \begin{align}
    w &\le \mathrm{tr}\left(\left(\frac{1}{2}\lbrace P_{\mathrm{r}},H\rbrace\right) \rho \right)  -  C_{\mathcal{R}}a +\frac{1}{\chi} \frac{\mathrm{e}^{-(\theta_0-y)\ell}}{1-\mathrm{e}^{-(\theta_0-y)}}.
\end{align}
Because $\rho = P_{\mathrm{out}}\rho P_{\mathrm{out}}$ and $[P_{\mathrm{r}},P_{\mathrm{out}}] = 0$, we may replace \begin{equation}
  \frac{1}{2}  \mathrm{tr} \left( \lbrace P_{\mathrm{r}},H\rbrace \rho \right) = \frac{1}{2}  \mathrm{tr} \left( \lbrace P_{\mathrm{r}},P_{\mathrm{out}}HP_{\mathrm{out}}\rbrace \rho \right) = \frac{1}{2} \mathrm{tr}\left( \lbrace P_{\mathrm{r}}, \widehat{H} \rbrace  \rho \right) \le Ep_{\mathrm{r}}. 
\end{equation}
Therefore, we see that \begin{equation}
  C_{\mathcal{R}} a - \frac{1}{\chi} \frac{\mathrm{e}^{-(\theta_0-y)\ell}}{1-\mathrm{e}^{-(\theta_0-y)}} \le \mathrm{tr}\left( (E - H) \omega \right) \label{eq:trEomega-1}
\end{equation}
Now use Lemma \ref{lem:omega-compare}: \begin{align}
    \mathrm{tr}\left( (E - H) \omega \right) &\le \lVert E -H\rVert \cdot \lVert \omega-\omega_{\mathrm{in}}\rVert_1 + \mathrm{tr}\left( (E - H) \omega_{\mathrm{in}} \right) \notag \\
    &\le (\Delta_{\mathrm{B}}+2\epsilon)n \cdot 2\sqrt{p_{\mathrm{r}}\delta_{\mathrm{r}}} + \mathrm{tr}\left((E - \widehat{H}) \omega_{\mathrm{in}}\right). \label{eq:trEomega-2}
\end{align}
In the second step, we used the fact that $\mathrm{spec}(H) \in [-\epsilon n, (\Delta_{\mathrm{B}}+\epsilon)n]$, where $\Delta_{\mathrm{B}}n$ is a crude upper bound on the total number of stabilizer generators in $H_0$.  Moreover, we used Corollary \ref{cor:stay-in} to show that $\omega_{\mathrm{in}}= P_{\mathrm{out}}\omega_{\mathrm{in}}P_{\mathrm{out}}$, allowing us to restore $\widehat{H}$ rather than $H$ in the second term.   Now use that \begin{equation}
    \mathrm{tr}\left((E - \widehat{H}) \omega_{\mathrm{in}}\right) \le \mathrm{tr}\left((E - \widehat{H})\mathrm{\Theta}(E - \widehat{H}) \omega_{\mathrm{in}}\right) \le (E-E_0) \mathrm{tr}(\Pi \omega_{\mathrm{in}}) \label{eq:trEomega-3}
\end{equation}
where $E_0 = \min(\widehat{H})$;  recall the definition of the projector $\Pi := \Omega(E)\rho$ in \eqref{eq:def_rho_def_pi}.   Note that \begin{equation}
    \min(\widehat{H}) \ge \min(H_0) + \min(\epsilon V) \ge -\epsilon n.
\end{equation} 

We will soon bound the right hand side of \eqref{eq:trEomega-3}, but before we do this, it will be useful to finally start picking good choices of all the parameters in the repair catalog, as we need to commit to certain choices to ensure that our bound is strong.  We choose \begin{subequations}
    \begin{align}
        \theta_0&=2y, \\
        \theta &= 3y, \\
        \nu &= \frac{2}{1-2\alpha_{\mathrm{max}}}\left(3\log 2 +(1+3\alpha_{\mathrm{max}})y\right).
    \end{align}
\end{subequations}
Recall that $y$ depended only on $z$ and the ratio $\ell^{-1}\log n$, so for practical purposes this is a rigid parameter for us.   In addition to \eqref{eq:zetaeta4}, if we have \eqref{eq:bound-zeta} along with \begin{equation} \label{eq:chi-finally}
    \chi = \frac{1-\alpha_{\mathrm{max}}}{\eta \alpha_{\mathrm{in}}}(2\nu + \theta) = \frac{1-\alpha_{\mathrm{max}}}{\eta \alpha_{\mathrm{in}}} \left(3y +\frac{4}{1-2\alpha_{\mathrm{max}}}\left(3\log 2 +(1+3\alpha_{\mathrm{max}})y\right)  \right)
\end{equation} 
then the two expressions for $c$ in \eqref{eq:lemma_def_c} are equal, and the inequality is moreover obeyed.  Note that $\chi$ is only finite when $\eta>0$, which is why linear confinement is essential in our proof, even though we have hardly talked about it at all after Lemma \ref{lem:repair-2-cases}!  We also note, for later, the useful inequality \begin{equation}\label{eq:chi-inequality}
    \chi >  \left(3(1-\alpha_{\mathrm{max}}) + \frac{4+12\alpha_{\mathrm{max}}}{1-2\alpha_{\mathrm{max}}}\right)\frac{y}{\Delta_{\mathrm{B}}} > \frac{7y}{\Delta_{\mathrm{B}}}.
\end{equation}
which follows from $\eta \le \Delta_{\mathrm{B}}$ and \eqref{eq:chi-finally}.  In order to ensure that $C_{\mathcal{R}} >0$, we choose to enforce that the negative two terms in \eqref{eq:def_CR} are at most $\frac{1}{3}$ as large as the positive term.  In particular this enforces the middle coefficient in the bound on $\epsilon$ in \eqref{eq:epsilon-bound}, along with
\begin{equation} \label{eq:def_kappa}
    \kappa = \frac{y+1}{12\chi \Delta_{\mathrm{B}}} < \frac{y}{6\chi \Delta_{\mathrm{B}}} < \frac{1}{42}.
\end{equation}
since $y\ge 1$; we also used the first minimum in \eqref{eq:epsilon-bound} to ensure the first inequality, and \eqref{eq:chi-inequality} for the second; for later purposes we will enforce the equality in \eqref{eq:def_kappa}.

Now we have:
\begin{lem} \label{lem:trPiomegain}
    The following inequality holds for some $n$-independent constants $C_0$ and $c_3$: \begin{equation}
         \mathrm{tr}(\Pi \omega_{\mathrm{in}}) \le C_0 \mathrm{e}^{-\min(\ell , c_3 n)} =:\delta_{\mathrm{in}}.\label{eq:trPiomegain}
\end{equation}
\end{lem}
\begin{proof}
We begin with the following basic observations.  Firstly, for any integer $s$, using Lemma \ref{lem:Qa}, 
    \begin{align}
        \mathrm{tr}\left( \Pi \mathcal{A}^{\circ m_\lambda} (P_{\mathrm{in}} \mathcal{R}_\lambda(\rho) P_{\mathrm{in}})\right) &\le \frac{1}{\Omega(E)}\mathrm{tr}\left( \Pi \mathcal{A}^{\circ m_\lambda} (P_{\mathrm{in}}\mathcal{R}_\lambda(I)P_{\mathrm{in}} )\right) = \frac{1}{\Omega(E)}\mathrm{tr}\left(\Pi \mathcal{A}^{\circ m_\lambda} \left(P_{\mathrm{in}} RF_\lambda^2 R P_{\mathrm{in}} \right) \right) \notag \\
        &\le  \frac{1}{\Omega(E)}\mathrm{tr}\left(\Pi \mathcal{A}^{\circ m_\lambda} \left(I\right) \right) \notag \\
        &\le \frac{1}{\Omega(E)}\mathrm{tr}\left( \left(\frac{2s}{c_{\mathcal{U}}n}\right)^{m_\lambda} \Pi Q_{s} + 2^{m_\lambda }\Pi(I-Q_s)  \right). \label{eq:tr_rho_1}
    \end{align}
    To get to the second line, we used the fact that $[RF_\lambda^2R, P_{\mathrm{in}}]=0$ and therefore $P_{\mathrm{in}}RF_\lambda^2R \le I$ holds as an operator identity.  Next, we also derive the inequality \begin{align}
        \mathrm{tr}\left( \Pi \mathcal{A}^{\circ m_\lambda} (P_{\mathrm{in}} \mathcal{R}_\lambda(\rho) P_{\mathrm{in}})\right) &\le \mathrm{tr}\left(  \mathcal{A}^{\circ m_\lambda} (P_{\mathrm{in}} \mathcal{R}_\lambda(\rho) P_{\mathrm{in}})\right) = \mathrm{tr}\left(P_{\mathrm{in}}RF_\lambda \rho F_\lambda R \right) \le \mathrm{tr}\left(\rho F_\lambda^2\right). \label{eq:tr_rho_2}
    \end{align}
    Now set \begin{equation}
        s := gn
    \end{equation} with O(1) constant $g$ which we will fix at the end.  Now the idea is to use \eqref{eq:tr_rho_1} as a bound on $\lambda$ with $|A|< a_*$, where $a_* = \mathrm{\Theta}(n)$ is a cutoff we will choose later, and use \eqref{eq:tr_rho_2} for $|A|>a_*$: \begin{align}
        \mathrm{tr}\left(\Pi \omega_{\mathrm{in}}\right) &\le  \sum_{\lambda = (A,R) \; : \; 0<|A|<a_*} \frac{1}{\Omega(E)}\mathrm{tr}\left( \left(\frac{2s}{c_{\mathcal{U}}n}\right)^{m_\lambda} \Pi Q_{s} + 2^{m_\lambda }\Pi(I-Q_s)  \right) \notag \\
        &\qquad + \sum_{\lambda = (A,R) \; : \; |A|\ge a_*} \mathrm{tr}\left(\rho F_\lambda^2\right) \notag \\
        &\le \sum_{\lambda = (A,R) \; : \; 0<|A|<a_*} \left( \left(\frac{2s}{c_{\mathcal{U}}n}\right)^{\kappa |A|-1}+ 2^{\kappa |A|} \mathrm{tr}(\rho(I-Q_s) ) \right) \notag \\
        & \qquad + \sum_{\lambda = (A,R) \; : \; |A|\ge a_*} \mathrm{tr}\left(\rho F_\lambda^2\right)  \label{eq:trPiomega}
    \end{align}
where we used \eqref{eq:def_m_lambda} in the second inequality to simplify.  

We now address each of the three terms in \eqref{eq:trPiomega} one at a time.   The first term is readily handled using Proposition \ref{prop:counting-clusters-p}.  We choose $g$ so that \begin{equation}
    y + \kappa \log \frac{2g}{c_{\mathcal{U}}} \le  -1, \label{eq:g_ineq_0}
\end{equation}
in which case we find \begin{equation}
    \sum_{\lambda = (A,R) \; : \; 0<|A|<a_*}\left(\frac{2s}{c_{\mathcal{U}}n}\right)^{\kappa |A|-1} \le  \sum_{m=\ell}^{a_*-1} \mathrm{e}^{ym}\left(\frac{2s}{c_{\mathcal{U}}n}\right)^{\kappa m-1}   < \frac{c_{\mathcal{U}}}{2g} \frac{\mathrm{e}^{-\ell}}{1-\mathrm{e}^{-1}}.
\end{equation}
We can combine \eqref{eq:g_ineq_0} with \eqref{eq:def_kappa} to provide to get a satisfactory choice: \begin{equation}
    g = \frac{1}{2}c_{\mathcal{U}}\mathrm{e}^{-12\chi \Delta_{\mathrm{B}}}.\label{eq:g_ineq_1}
\end{equation}
To bound $\mathrm{tr}(\Pi(I-Q_s))$, we use a technique which was developed in \cite{Yin:2024jad} and later coined ``energy-space localization".   In the context of our problem, it reads as follows: \begin{lem}[Energy-space localization]\label{lem:localization}
 If $\mu>4\epsilon$ and $E<\mu n$, the following inequality holds: 
    \begin{equation}
        \mathrm{tr}(\rho(I-Q_s)) \le \mathrm{e}^{-f (s-s_E)}, \label{eq:energyspacelocalization}
    \end{equation}
    where \begin{equation} \label{eq:def_f}
        f := \frac{1}{qz} \log \frac{\mu}{2\epsilon}
    \end{equation} and  \begin{equation}
        s_E :=  qz \left(1+ \left\lceil \frac{2\mu + \epsilon}{qz} n\right\rceil \right) - \log \frac{\mu}{\mu-2\epsilon} =: \mu^\prime n.
    \end{equation}
\end{lem}
\begin{proof}
    The proof directly follows \cite{Yin:2024jad}, but is simple enough that we may redo it here for the reader's benefit.    Let $|\psi\rangle$ be a non-trivial eigenstate of $\widehat{H}$; i.e. $P_{\mathrm{out}}|\psi\rangle = |\psi\rangle $.   Write $\widehat{H}|\psi\rangle = E|\psi\rangle$ and $\langle \psi|\psi\rangle = 1$.   Let us expand out \begin{equation}
        |\psi\rangle =: \sum_{m=0}^{\Delta_{\mathrm{B}}n/qz} c_m|\psi_m\rangle 
    \end{equation}
    where $c_m \ge 0$ are real, $|\psi_m\rangle$ is normalized, and \begin{equation}
       \mathbb{I}[m^\prime qz \le H_0 < (m^\prime+1)qz] |\psi_m\rangle  = \delta_{mm^\prime}|\psi_m\rangle.
    \end{equation}
    Namely, $|\psi_m\rangle$ keeps track of how many checks are violated in each term in the wave function, within an interval of width $qz$.   Extensivity, $q$-locality and the LDPC condition imply that \begin{equation}
       \left| \langle \psi_{m^\prime} |V|\psi_m \rangle \right| \le \mathbb{I}\left(|m-m^\prime| \le 1\right) \cdot n.
    \end{equation}
    Critically, we can only change the ``bin" $m$ by at most 1 with the perturbation.  This ``energy-space" transformation thus reduces the many-body Schr\"odinger equation to a one-dimensional problem!  
    Now consider evaluating \begin{equation}
        0 = \langle \psi_m| \widehat{H}-E|\psi\rangle = \sum_{m^\prime=m-1}^{m+1} \epsilon  \langle \psi_m|V|\psi_{m^\prime}\rangle  c_{m^\prime} + (\langle \psi_m|H_0|\psi_m\rangle -E)c_m.
    \end{equation}
    Let $m_{\mathrm{max}} < \Delta_{\mathrm{B}}n/qz$ be the largest possible value of $m$.  We see that \begin{equation}
        |c_{m_{\mathrm{max}}}| < \frac{2 \epsilon n}{qzm_{\mathrm{max}}-E- \epsilon n} c_{m_{\mathrm{max}}-1}.
    \end{equation}
    We can iterate this argument downwards: so long as \begin{equation}
        qzm-E -\epsilon n > \mu n, \label{eq:mminusE}
    \end{equation}we see that for every $s^\prime > s$, since $E<\mu n$, \begin{equation}
        |c_{m^\prime}|\le \left(\frac{2\epsilon}{\mu }\right)^{m^\prime -m}|c_m|.
    \end{equation}
    If we terminate this bound at \begin{equation}
        m = \left\lceil \frac{2\mu + \epsilon}{qz} n\right\rceil,
    \end{equation} 
    then \begin{equation}
        \langle \psi |I-Q_s|\psi \rangle \le \mathrm{e}^{-f (s-s_E)}, \label{eq:energyspacelocalization2}
    \end{equation} follows from geometrically summing over the weight of all $c_{m^\prime}$ for $m^\prime \ge \lfloor s/qz\rfloor $.  \eqref{eq:energyspacelocalization2}, which holds for every eigenstate, certainly  implies the weaker average over low-energy eigenstates of $\widehat{H}$, \eqref{eq:energyspacelocalization}. 
\end{proof}

Now we apply Lemma \ref{lem:localization} to bound the second term of \eqref{eq:trPiomega}: \begin{align} \label{eq:many-violated-check}
    \sum_{\lambda = (A,R) \; : \; 0<|A|<a_*}  2^{\kappa |A| } \mathrm{tr}(\rho(I-Q_s) )  &\le \sum_{m=\ell}^{a_*-1} \mathrm{e}^{(y+\kappa \log 2)m}\mathrm{e}^{-f(s-s_E)} \notag \\
    &\le \frac{\mathrm{e}^{(y+\kappa \log 2)a_*}\mathrm{e}^{-f(s-s_E)}}{1-\mathrm{e}^{-(y+\kappa \log 2)}}.
\end{align}
We handle the third term of \eqref{eq:trPiomega} similarly.  Choose a cutoff $s^\prime$ and write  \begin{equation}
    \mathrm{tr}\left(\rho F_\lambda^2\right)  = \mathrm{tr}\left(\rho F_\lambda^2 Q_{s^\prime}\right) +  \mathrm{tr}\left(\rho F_\lambda^2 (I-Q_{s^\prime})\right).
\end{equation}
Use Lemma \ref{lem:localization} to bound the second term (using that $\sum F_\lambda^2 \le I$ and $[F_\lambda,I-Q_{s^\prime}]=0$ to simplify) and Corollary \ref{cor:exp-bound} to bound the first: \begin{equation}
    \sum_{\lambda = (A,R) \; : \; |A|\ge a_*} \mathrm{tr}\left(\rho F_\lambda^2\right) \le \frac{\mathrm{e}^{\chi s^\prime -(\theta-y)a_*}}{1-\mathrm{e}^{-(\theta-y)}} + \mathrm{e}^{-f(s^\prime -s_E)}. \label{eq:Piomega3rdterm}
\end{equation}

 Finally, we should pick good choices of the constants $s$ (i.e. $g$), $s^\prime$, $a_*$.  For sufficiently large $n$, 
 \begin{equation}
     \mu^\prime < 2(\mu+\epsilon) < 3\mu .
 \end{equation}   We then take \begin{equation}
    s^\prime = 6\mu n \ge 2s_E.
\end{equation}
To ensure that \eqref{eq:Piomega3rdterm} is exponentially small in $n$, we pick \begin{equation}
    a_* = \frac{6\chi \mu }{y}n = \frac{2\chi s^\prime}{\theta-y}.
\end{equation}
To ensure that \eqref{eq:many-violated-check} is also exponentially small in $n$, we want \begin{equation}
    (y+\kappa \log 2)a_* = \frac{y+\kappa \log 2}{y} 6\chi \mu n < f(s-3\mu n) .
\end{equation}
Using \eqref{eq:def_f} with $\mu > 4\epsilon$, it suffices to ensure that \begin{equation}
    g-3\mu > \frac{6qz\chi \mu }{y\log 2}(y+\kappa \log 2). \label{eq:g3mu}
\end{equation}
Combining \eqref{eq:g3mu} with \eqref{eq:g_ineq_1} we find \begin{equation}
    \mu < \left(3 +\frac{6qz\chi}{\log 2} \frac{y+\kappa \log 2}{y}  \right)^{-1} \frac{c_{\mathcal{U}}\mathrm{e}^{-12\chi \Delta_{\mathrm{B}}}}{2}.
\end{equation}
Since $y>1$ and $(1+\kappa \log 2)/(y\log 2) < 2$ using \eqref{eq:def_kappa}, we find that our bound on $\mu$ in \eqref{eq:def_mu} is more conservative, and certainly valid to ensure all of the above inequalities hold.   \eqref{eq:trPiomegain} then  follows from combining \eqref{eq:trPiomega}, \eqref{eq:many-violated-check}, \eqref{eq:Piomega3rdterm} and the choices of constants in this paragraph.
\end{proof}

Combining \eqref{eq:trEomega-1}, \eqref{eq:trEomega-2}, \eqref{eq:trEomega-3} and Lemma \ref{lem:trPiomegain} we find: \begin{align}
     C_{\mathcal{R}} a  &\le (\Delta_{\mathrm{B}}+2\epsilon)n \left(2\sqrt{p_{\mathrm{r}}\delta_{\mathrm{r}}} + \delta_{\mathrm{in}}\right) + \frac{1}{\chi} \frac{\mathrm{e}^{-(\theta_0-y)\ell}}{1-\mathrm{e}^{-(\theta_0-y)}} \notag \\
     & \le (\Delta_{\mathrm{B}}+2\epsilon)n  \delta_{\mathrm{in}}+ (\Delta_{\mathrm{B}}+2\epsilon)^2 n^2 \frac{2}{C_{\mathcal{R}}}\delta_{\mathrm{r}} + \frac{C_{\mathcal{R}} p_{\mathrm{r}}}{2}  + \frac{1}{\chi} \frac{\mathrm{e}^{-(\theta_0-y)\ell}}{1-\mathrm{e}^{-(\theta_0-y)}}.
\end{align}
In the second line, we use a clever application of $a+b \ge 2\sqrt{ab}$ which follows from $(\sqrt{a}-\sqrt{b})^2 \ge 0$.  Now use \eqref{eq:a-ineq-pr} to find \begin{equation}
    a \le \frac{2}{C_{\mathcal{R}}}(\Delta_{\mathrm{B}}+2\epsilon)n\delta_{\mathrm{in}} + \left(\frac{2}{C_{\mathcal{R}}} (\Delta_{\mathrm{B}}+2\epsilon)n\right)^2 \delta_{\mathrm{r}} + \frac{2}{C_{\mathcal{R}}\chi} \frac{\mathrm{e}^{-(\theta_0-y)\ell}}{1-\mathrm{e}^{-(\theta_0-y)}} \label{eq:last-a-ineq}
\end{equation}
Corollary \ref{cor:min-repair-size} shows that, recalling $\mathcal{F}$ as defined in \eqref{eq:def_mathcalF}: \begin{equation}
    a= \mathrm{tr}\left(\overline{A}\rho \right) = \mathrm{tr}\left(P_{\mathrm{out}}\overline{A} P_{\mathrm{out}}\rho \right) \ge \ell(1-\delta_{\mathrm{r}})  \mathcal{F}. \label{eq:re-introduce-F}
\end{equation}  
Combining \eqref{eq:last-a-ineq} and \eqref{eq:re-introduce-F}, together with bounds on $\delta_{\mathrm{r}}$ in Lemma \ref{lem:repair-2-cases} and $\delta_{\mathrm{in}}$ in Lemma~\ref{lem:trPiomegain},  shows that for sufficiently large $n$ and sufficiently large constant $c_1$, we have \eqref{eq:def_mathcalF} for an O(1) constant $c_2$ (since $\ell \le n$). 

\subsection{Proof of Corollary \ref{cor:extensive}}\label{sec:cor-proof}
The proof of this corollary uses the same Peierls repair technology introduced above (albeit in a much more rudimentary way).  Start with the following simple observation: 
\begin{lem}
    If we can construct $M$ orthonormal states $|\psi_a\rangle_{a=1,\ldots, M}$ with $P_{\mathrm{out}}|\psi_a\rangle = |\psi_a\rangle$ and  \begin{equation}
    \langle \psi_a|\widehat{H}|\psi_a\rangle \le \frac{E}{2},\label{eq:Eover2}
\end{equation}
then if $E_0$ is the smallest eigenvalue of $\widehat{H}$ in $P_{\mathrm{out}}\mathcal{H}$,  \begin{equation}
    \Omega(E) \ge \frac{M}{2} \frac{E}{E-E_0}. \label{eq:OmegaMbound}
\end{equation}
\end{lem}
\begin{proof}
    Recall the projector $\Pi$ defined in Theorem \ref{thm:qpc}; we have that \begin{equation}
        \widehat{H} \ge E_0 \Pi + E(I-\Pi). \label{eq:widehatHE0}
    \end{equation}
    Using \eqref{eq:Eover2} and \eqref{eq:widehatHE0}: \begin{equation}
        M\frac{E}{2} \ge  ME - (E-E_0) \sum_{a=1}^M \langle \psi_a|\Pi|\psi_a\rangle \ge ME - (E-E_0)\Omega(E) .
    \end{equation}
    Rearranging this equation we find \eqref{eq:OmegaMbound}.
\end{proof}

It is easy to construct the needed $|\psi_a\rangle$. Suppose that the well is centered around syndrome $\tau_J$.  Given the reinsertion set $\mathcal{U}$ (Definition \ref{def:reinsertion}) with $\mathrm{\Theta}(n)$ elements, we may consider the collection of $2^{|\mathcal{U}|}$ possible syndromes made by acting with any subset of the errors $T_u$ ($u\in \mathcal{U}$) identified above; Proposition \ref{prop:stay-in} ensures that all such states lie inside $P_{\mathrm{out}}$.   More concretely, let us consider the subset of such states with exactly $M_0 = \beta n$ errors (we will choose the constant $\beta$ shortly).  These are eigenvectors of $H_0$ but not of $\widehat{H}$.  The number of such states is \begin{equation}
    M = 2^k \left(\begin{array}{c} c_{\mathcal{U}}n \\ \beta n  \end{array}\right) > 2^k 2^{n h(c_{\mathcal{U}}/\beta)/2}
\end{equation}
where $h(x) := -x\log x - (1-x)\log(1-x)$ is the binary entropy function (we have given ourselves some slack in the bound above by dividing $h$ by 2, so we may work at large but finite $n$).  

The last thing to verify is that $E=\mu n$ and $E_0$ are sufficiently far apart so that the bound \eqref{eq:OmegaMbound} is meaningful. Applying Definition \ref{def:good-syndrome} to the entire set of qubits, we see that for any encoded logical state $|\phi\rangle$,  \begin{equation}
    \left( \langle \phi| \otimes \langle \tau_J|\right) W^\dagger \widehat{H}W \left(|\phi\rangle \otimes |\tau_J\rangle \right) \le \lVert \epsilon V \rVert + \zeta n \le (\zeta+\epsilon)n.
\end{equation}
Therefore, choose $\zeta$ and $\epsilon$ so that \begin{equation}
    \max(\zeta,\epsilon) \le \frac{\mu}{8}.
\end{equation}
Choose any $\beta$ such that \begin{equation}
    \beta \Delta_{\mathrm{B}}n \le \frac{\mu}{4}n.
\end{equation}
This ensures that if $\tau$ is the resulting syndrome after applying the errors,  \begin{equation}
     \left( \langle \phi| \otimes \langle \tau|\right) W^\dagger \widehat{H}W \left(|\phi\rangle \otimes |\tau\rangle \right) \le (\zeta+\epsilon + \beta \Delta_{\mathrm{B}})n \le \frac{\mu}{2}n.
\end{equation}
\eqref{eq:OmegaMbound} then provides that \begin{equation}
    \Omega(E) \ge 2^{k-1 + n h(c_{\mathcal{U}}/\beta)/2} \frac{\mu}{\mu/2} = 2^{k + n h(c_{\mathcal{U}}/\beta)/2}. \label{eq:OmegaEbound}
\end{equation}
Combining \eqref{eq:OmegaEbound} with \eqref{eq:trPgood} verifies that there is an extensive number of orthogonal states supported in each well with an emergent logical symmetry algebra (due to Theorem \ref{thm:main}).

 \section{Emergent symmetry in perturbed codes}
Finally, we are ready to establish the robust emergent symmetry advertised by Theorem \ref{thm:main}.  Before doing so there is one more simple technical ingredient: a quantum bottleneck theorem \cite{Gamarnik:2024hyk,RakovszkyEtAl2026Bottlenecks} simplified to unitary dynamics.
 
 \subsection{Unitarity implies typical states avoid a bottleneck}
Our first result is a simple and general result about bottleneck theorems for unitary quantum dynamics.   The statement of the theorem is rather technical, and we will explain the implications of it afterwards, along with some useful corollaries. 
\begin{thm}[Unitary quantum bottleneck theorem] \label{thm:unitary}
Consider a Hilbert space \begin{equation}
    \mathcal{H} := \mathcal{H}_A \oplus \mathcal{H}_B\oplus \mathcal{H}_C
\end{equation}
with \begin{equation}
    D_{A,B,C} := \dim(\mathcal{H}_{A,B,C}).
\end{equation}
and a Hamiltonian $H\in \mathrm{End}(\mathcal{H})$ which has the following block structure: \begin{equation}
    H = \left(\begin{array}{ccc} H_{AA} &\ H_{AB} &\ 0 \\ H_{BA} &\ H_{BB} &\ H_{BC} \\ 0 &\ H_{CB}&\ H_{CC} \end{array}\right).
\end{equation}
Define projectors $P_{A,B,C}$ onto the three parts of the Hilbert space.   Consider any density matrix $\rho$ supported in $AB$: \begin{equation}
    P_C \rho P_C = 0.
\end{equation} 
Then defining \begin{equation}
    \widehat{H} := (I-P_C)H(I-P_C),
\end{equation} an orthogonal projection matrix $\Pi$ obeying $[\Pi, \widehat{H}]=0$ and $\Pi \le I-P_C$, \begin{equation}
    \mathsf{D}_t := \left( \mathrm{e}^{-\mathrm{i}Ht} - \mathrm{e}^{-\mathrm{i}\widehat{H}t}\right)\Pi,
\end{equation}
and \begin{equation}
    \mathsf{B}_T := \frac{1}{T}\int\limits_0^T \mathrm{d}t \; \Pi \mathrm{e}^{\mathrm{i}\widehat{H}t}P_B\mathrm{e}^{-\mathrm{i}\widehat{H}t}\Pi.
\end{equation}
Then the following inequality holds for any $T\ge |t|$: \begin{equation}
    \mathsf{D}_t^\dagger \mathsf{D}_t \le \lVert H_{CB}\rVert_\infty^2 |t|T \cdot \mathsf{B}_T. \label{eq:weird-bottleneck-1}
\end{equation}
\end{thm}
\begin{proof}
    Without loss of generality we take $t>0$. Begin with the Duhamel identity: \begin{align}
        \mathsf{D}_t = -\mathrm{i}\int\limits_0^t \mathrm{d}s \mathrm{e}^{-\mathrm{i}H(t-s)}H_{CB}\mathrm{e}^{-\mathrm{i}\widehat{H}s}\Pi .
    \end{align}
    Then for any $|\psi\rangle$, we have \begin{align}
        \left\lVert \mathsf{D}_t |\psi\rangle \right\rVert  \le \int\limits_0^t \mathrm{d}s \; \left\lVert H_{CB} \mathrm{e}^{-\mathrm{i}\widehat{H}s}  \Pi |\psi\rangle  \right\rVert \le \lVert H_{CB}\rVert  \cdot \int\limits_0^t \mathrm{d}s \; \left\lVert P_B \mathrm{e}^{-\mathrm{i}\widehat{H}s}\Pi |\psi\rangle \right\rVert.  
    \end{align}
    Squaring both sides and using the Cauchy-Schwarz inequality: \begin{equation} \label{eq:weird-bottleneck-2}
        \langle \psi| \mathsf{D}_t^\dagger \mathsf{D}_t |\psi\rangle \le \lVert H_{CB}\rVert^2 t \int\limits_0^t \mathrm{d}s \; \langle \psi| \Pi \mathrm{e}^{\mathrm{i}\widehat{H}s}P_B\mathrm{e}^{-\mathrm{i}\widehat{H}s}\Pi |\psi\rangle \le \lVert H_{CB}\rVert^2 tT \langle \psi|\mathsf{B}_T|\psi\rangle 
    \end{equation}
    for any $T\ge t$; the last step follows from positivity of the integrand.  Since \eqref{eq:weird-bottleneck-2} holds for any $|\psi\rangle$, we deduce \eqref{eq:weird-bottleneck-1}.
\end{proof}

To understand the value of Theorem \ref{thm:unitary}, take the trace of both sides of \eqref{eq:weird-bottleneck-1}: \begin{equation}
    \mathrm{tr}\left(\mathsf{D}_t^\dagger \mathsf{D}_t \right) = \mathrm{tr}\left(\Pi \mathsf{D}_t^\dagger \mathsf{D}_t \Pi  \right) \le \lVert H_{CB}\rVert^2 tT \cdot  \mathrm{tr}(\mathsf{B}_T) = \lVert H_{CB}\rVert^2 tT \cdot \mathrm{tr}(\Pi P_B).
\end{equation}
If we knew that $\mathrm{tr}(\Pi P_B) \ll \mathrm{tr}(\Pi)$, then we would see that in \emph{typical} states in $\Pi$, we could approximate $\mathrm{e}^{-\mathrm{i}Ht}|\psi\rangle \approx \mathrm{e}^{-\mathrm{i}\widehat{H}t}|\psi\rangle$ for sufficently small $t$.  We can make this a little more precise in two useful ways, which we collect as the two corollaries below.

\begin{cor}\label{cor:unitary-rho}
    Consider the setting of Theorem \ref{thm:unitary}.  Let $\rho = \Pi \rho \Pi$ be a density matrix with \begin{equation}
        \rho \le f \frac{\Pi}{\mathrm{tr}(\Pi)};
    \end{equation}
    namely $f$ is the largest possible eigenvalue of $\rho$.  Then the following two inequalities hold: \begin{subequations}
        \begin{align}
            \lVert \mathsf{D}_t \sqrt{\rho}\rVert_2 &\le \lVert H_{CB}\rVert_\infty |t| \cdot \sqrt{f\frac{\mathrm{tr}(\Pi P_B)}{\mathrm{tr}(\Pi)}}, \label{eq:Dtrho_1} \\
            \left\lVert \mathrm{e}^{\mathrm{i}Ht}\rho \mathrm{e}^{-\mathrm{i}Ht} -  \mathrm{e}^{\mathrm{i}\widehat{H}t}\rho \mathrm{e}^{-\mathrm{i}\widehat{H}t} \right\rVert_1 &\le 2 \lVert H_{CB}\rVert_\infty |t| \cdot \sqrt{f\frac{\mathrm{tr}(\Pi P_B)}{\mathrm{tr}(\Pi)}}. \label{eq:Dtrho_2}
        \end{align}
    \end{subequations}
\end{cor}
\begin{proof}
    Note that \begin{align}
        \lVert \mathsf{D}_t \sqrt{\rho }\rvert_2^2 &= \mathrm{tr}\left( \rho \mathsf{D}_t^\dagger \mathsf{D}_t \right) \le \lVert H_{CB}\rVert_\infty^2 |t|T \cdot  \mathrm{tr}(\rho \mathsf{B}_T) \le \frac{\lVert H_{CB}\rVert_\infty^2 |t|T f}{\mathrm{tr}(\Pi)} \int\limits_0^T \frac{\mathrm{d}s}{T} \mathrm{tr}\left(\Pi \mathrm{e}^{\mathrm{i}\widehat{H}s}P_B \mathrm{e}^{-\mathrm{i}\widehat{H}s} \Pi \right) \notag \\
        &\le \frac{\lVert H_{CB}\rVert_\infty^2 |t|T f}{\mathrm{tr}(\Pi)} \mathrm{tr}(P_B\Pi)
    \end{align}
    which is \eqref{eq:Dtrho_1}.  Now apply H\"older's inequality to $Z = \mathrm{e}^{-\mathrm{i}Ht}\sqrt{\rho}$ and $\widehat{Z} = \mathrm{e}^{-\mathrm{i}\widehat{H}t}\sqrt{\rho}$: \begin{align}
        \left\lVert \mathrm{e}^{-\mathrm{i}Ht}\rho \mathrm{e}^{\mathrm{i}Ht} -  \mathrm{e}^{-\mathrm{i}\widehat{H}t}\rho \mathrm{e}^{\mathrm{i}\widehat{H}t} \right\rVert_1 &= \left\lVert ZZ^\dagger - \widehat{Z}\widehat{Z}^\dagger  \right\rVert_1  = \left\lVert \left(Z - \widehat{Z}\right)Z^\dagger + \widehat{Z}\left(Z - \widehat{Z}\right)^\dagger  \right\rVert_1 \notag \\
        &\le  \left(\left\lVert \widehat{Z}\right\rVert_2 + \left\lVert Z\right\rVert_2\right)\left\lVert Z- \widehat{Z}\right\rVert_2 =2 \left\lVert \mathsf{D}_t \sqrt{\rho}\right\rVert_2. \label{eq:Dtrho_3}
    \end{align}
    Combining \eqref{eq:Dtrho_1} with \eqref{eq:Dtrho_3} gives \eqref{eq:Dtrho_2}.
\end{proof}

\begin{cor}\label{cor:unitary-proj}
    Consider the setting of Theorem \ref{thm:unitary}.  Pick $0<\xi<1$, and define the spectral projector \begin{equation}
        P_{\text{good}, T, \xi} := \Pi \cdot  \mathbb{I}(\mathsf{B}_T \le \xi )  \cdot \Pi.
    \end{equation}Then \begin{equation}
        \mathrm{tr}(P_{\mathrm{good}, T, \xi}) \ge \mathrm{tr}(\Pi) - \frac{1}{\xi}\mathrm{tr}(P_B\Pi) \label{eq:trPgoodTxi}
    \end{equation}
    and, for $0<|t|<T$, \begin{equation}
        \left\lVert  \left( \mathrm{e}^{-\mathrm{i}Ht} - \mathrm{e}^{-\mathrm{i}\widehat{H}t}\right) P_{\mathrm{good},T,\xi} \right\rVert_\infty  \le \lVert H_{CB}\rVert\sqrt{|t|T\xi }. \label{eq:DtPgood}
    \end{equation}
\end{cor}
\begin{proof}
    \eqref{eq:trPgoodTxi} comes from Markov's inequality: \begin{equation}
        \mathrm{tr}(\mathsf{B}_T) = \mathrm{tr}(P_B\Pi) \ge \xi \cdot  \mathrm{tr}(\Pi - P_{\mathrm{good},T,\xi}).
    \end{equation}
    Next, conjugate \eqref{eq:weird-bottleneck-1} by $P_{\mathrm{good},T,\xi}$: \begin{equation}
       P_{\mathrm{good},T,\xi}\mathsf{D}_t^\dagger \mathsf{D}_t  P_{\mathrm{good},T,\xi} \le \lVert H_{CB}\rVert_\infty^2 |t|T\xi P_{\mathrm{good},T,\xi}.
    \end{equation}
    Since $\mathsf{D}_t P_{\mathrm{good},T,\xi} = (\mathrm{e}^{-\mathrm{i}Ht} - \mathrm{e}^{-\mathrm{i}\widehat{H}t})\Pi P_{\mathrm{good},T,\xi} =  (\mathrm{e}^{-\mathrm{i}Ht} - \mathrm{e}^{-\mathrm{i}\widehat{H}t}) P_{\mathrm{good},T,\xi} $, we obtain \eqref{eq:DtPgood}.
\end{proof}

 \subsection{Proof of Theorem \ref{thm:main}}\label{sec:thmproof}
Consider the following decomposition of the Hilbert space: \begin{equation}
     \mathcal{H} = \mathcal{H}_{J,\mathrm{in}} \oplus (\mathcal{H}_{J,\mathrm{out}} \ominus \mathcal{H}_{J,\mathrm{in}}) \oplus (\mathcal{H}\ominus \mathcal{H}_{J,\mathrm{out}}).
 \end{equation}
 Then $\widehat{H}$ has exactly the same meaning in the statement of Theorem \ref{thm:main} as it does in Theorem~\ref{thm:unitary}.   Next, \begin{equation} \label{eq:epsilon-n}
     \lVert (I-P_{\mathrm{out}})H(P_{\mathrm{out}}-P_{\mathrm{in}})\rVert \le \epsilon \lVert V\rVert \le \epsilon n
 \end{equation} 
 since $H_0$ commutes with all the syndrome projectors and therefore the bottleneck projectors.
 Theorem \ref{thm:no-logical-error} shows that there exist operators $\widetilde{B}$ and $\widetilde{H}$ us that using the encoding isometry, \begin{subequations}
     \begin{align}
         W^\dagger \widehat{H} W &=: I\otimes \widetilde{H}, \\
         W^\dagger (P_{\mathrm{out}}-P_{\mathrm{in}}) W &=: I\otimes \widetilde{P}, \\
         W^\dagger \mathsf{B}_T W &=: I\otimes \widetilde{B} = I\otimes \int\limits_0^T \frac{\mathrm{d}t}{T} \mathrm{e}^{\mathrm{i}\widetilde{H}t}\widetilde{P}\mathrm{e}^{-\mathrm{i}\widetilde{H}t}.
     \end{align}
 \end{subequations} 
 Theorem \ref{thm:qpc} gives that for sufficiently small values of $\epsilon$, $\mu$ and $\zeta$: \begin{equation}
     \frac{\mathrm{tr}((P_{\mathrm{out}}-P_{\mathrm{in}})\Pi)}{\mathrm{tr}(\Pi)} < \mathrm{e}^{-c_2 \ell }.
 \end{equation}
 
 Following Corollary \ref{cor:unitary-proj}, define the good projector \begin{equation}
     P_{\mathrm{good}} := W \left(I \otimes \mathbb{I}[\widetilde{B} \le \xi ] \right) W^\dagger =: W \left(I \otimes \widetilde{P}_{\mathrm{good}} \right) W^\dagger.
 \end{equation}
 Taking the parameters $T=t_*$ given in \eqref{eq:long-time-bound} and \begin{equation}
     \xi = \mathrm{e}^{-c\ell /2},
 \end{equation}
 we see that \eqref{eq:trPgoodTxi}  implies \eqref{eq:trPgood}, while \eqref{eq:DtPgood} and \eqref{eq:epsilon-n}  implies that for $|t|<t_*$, \begin{equation}
     \left\lVert  \left( \mathrm{e}^{-\mathrm{i}Ht} - \mathrm{e}^{-\mathrm{i}\widehat{H}t}\right) P_{\mathrm{good}} \right\rVert_\infty = \left\lVert  \mathrm{e}^{-\mathrm{i}Ht}W \widetilde{P}_{\mathrm{good}}- W \mathrm{e}^{-\mathrm{i}\widetilde{H}t} \widetilde{P}_{\mathrm{good}}  \right\rVert_\infty < \epsilon n t_* \mathrm{e}^{-c\ell/4} < \mathrm{e}^{-c\ell/8}.
 \end{equation}
 Using Proposition \ref{prop:W-on-L} and defining \begin{equation}
     \widetilde{\mathsf{D}}_t := \left(\mathrm{e}^{-\mathrm{i}Ht}- \mathrm{e}^{-\mathrm{i}\widehat{H}t}\right)W = \mathrm{e}^{-\mathrm{i}Ht}W - W\left( I \otimes \mathrm{e}^{-\mathrm{i}\widetilde{H}t} \right),
 \end{equation} notice that Theorem \ref{thm:no-logical-error} implies \begin{equation}
     \mathrm{e}^{-\mathrm{i}Ht} \left(\overline{L}(t)  - \overline{L}\right)W =  \overline{L}\mathrm{e}^{-\mathrm{i}Ht}W - \mathrm{e}^{-\mathrm{i}Ht}W(\widetilde{L}\otimes I) = \overline{L}\widetilde{\mathsf{D}}_t - \widetilde{\mathsf{D}}_t (\widetilde{L}\otimes I).
 \end{equation}
 Combining the previous three equations: \begin{align}
     \left\lVert \left(\overline{L}(t)-\overline{L} \right) P_{\mathrm{good}} \right\rVert &= \left\lVert \left(\overline{L} \widetilde{\mathsf{D}}_t  - \widetilde{\mathsf{D}}_t (\widetilde{L}\otimes I) \right) (I\otimes \widetilde{P}_{\mathrm{good}})W^\dagger  \right\rVert \notag \\
     &= \left\lVert \overline{L} \left(\mathrm{e}^{-\mathrm{i}Ht} - \mathrm{e}^{-\mathrm{i}\widehat{H}t}\right)P_{\mathrm{good}} -\left(\mathrm{e}^{-\mathrm{i}Ht} - \mathrm{e}^{-\mathrm{i}\widehat{H}t}\right)P_{\mathrm{good}} \overline{L}   \right\rVert \le 2 \mathrm{e}^{-c_2\ell/8}.
 \end{align}
 In the statement of Theorem \ref{thm:main} we have $\rho = P_{\mathrm{good}}\rho P_{\mathrm{good}}$; therefore \begin{equation}
     \mathrm{tr}\left( \rho \left(\overline{L}(t)-\overline{L}\right)^\dagger \left(\overline{L}(t)-\overline{L}\right)\right) = 2 - \mathrm{tr}\left(\rho \left(\overline{L}(t)^\dagger \overline{L} + \overline{L}^\dagger \overline{L}(t)\right) \right) \le 4\mathrm{e}^{-c_2\ell /4},
 \end{equation}
 which implies \eqref{eq:logical-lives}.
 
 \section*{Acknowledgments}
\addcontentsline{toc}{section}{Acknowledgments}
  The conceptual development of this project along with the calculations were collaboratively done with ChatGPT 6 Pro.  Codex 6 Ultra drew the figures and prepared BibTeX files.  I wrote the text without AI and take responsibility for all content. 

\begin{appendix}

\makeatletter

% Undo APS/RevTeX's "Appendix A:" heading format.

\let\@sectioncntformat\@seccntformat

\let\@hangfrom@section\@hang@from

% Make appendix section headings flush-left, with ordinary "A  Title" format.

\renewcommand\section{\@ifstar{\AndySectionStar}{\@startsection{section}{1}{\z@}%

  {-3.5ex \@plus -1ex \@minus -.2ex}%

  {2.3ex \@plus .2ex}%

  {\normalfont\Large\bfseries}}}

\renewcommand\subsection{\@ifstar{\AndySubsectionStar}{\@startsection{subsection}{2}{\z@}%

  {-3.25ex\@plus -1ex \@minus -.2ex}%

  {1.5ex \@plus .2ex}%

  {\normalfont\large\bfseries}}}

\renewcommand\subsubsection{\@ifstar{\AndySubsubsectionStar}{\@startsection{subsubsection}{3}{\z@}%

  {-3.25ex\@plus -1ex \@minus -.2ex}%

  {1.5ex \@plus .2ex}%

  {\normalfont\normalsize\bfseries}}}

\makeatother

\renewcommand{\thesubsection}{\thesection.\arabic{subsection}}
\renewcommand{\theequation}{\thesection.\arabic{equation}}
\renewcommand{\thesubsubsection}{\thesubsection.\arabic{subsubsection}}
% RevTeX's appendix environment reinstates its own section format; reset it
% here so appendix section headings remain flush-left as in the main text.
\makeatletter
\renewcommand\section{\@ifstar{\AndySectionStar}{\@startsection {section}{1}{-\parindent}%
  {-3.5ex \@plus -1ex \@minus -.2ex}%
  {2.3ex \@plus .2ex}%
  {\normalfont\Large\bfseries}}}
\renewcommand\subsection{\@ifstar{\AndySubsectionStar}{\@startsection{subsection}{2}{-\parindent}%
  {-3.25ex\@plus -1ex \@minus -.2ex}%
  {1.5ex \@plus .2ex}%
  {\normalfont\large\bfseries}}}
\renewcommand\subsubsection{\@ifstar{\AndySubsubsectionStar}{\@startsection{subsubsection}{3}{-\parindent}%
  {-3.25ex\@plus -1ex \@minus -.2ex}%
  {1.5ex \@plus .2ex}%
  {\normalfont\normalsize\bfseries}}}
\makeatother

\end{appendix}

% Standard article-style References heading.  RevTeX/natbib normally supplies
% its own bibliography heading; here we suppress that heading and insert a
% section-style heading that is also included in the table of contents.
% Do not wrap \bibliography in a TeX group: RevTeX records bibliography files
% globally, and grouping can lead to a second notes-only \bibdata line in the
% .aux file, which BibTeX rejects as "another \bibdata command".
\phantomsection
\section*{References}
\addcontentsline{toc}{section}{References}
\makeatletter
\let\bibsection\relax
\makeatother
\bibliography{thebib}
\end{document}